\documentclass[lettersize,journal]{IEEEtran}

\usepackage{amsmath}
\usepackage{mathtools}
\usepackage{amssymb, color}
\usepackage{graphicx} 
\usepackage{enumitem}
\usepackage{booktabs}
\usepackage{algorithm}
\usepackage{algpseudocode}
\usepackage{amsthm, bbm}

\newtheorem{theorem}{Theorem}

\newtheorem{corollary}{Corollary}

\usepackage{amsmath}
\DeclareMathOperator*{\argmax}{arg\,max}

\usepackage{hyperref}
\hypersetup{
    colorlinks=true,
    linkcolor=blue,
    citecolor=blue,
    urlcolor=blue,
}

\usepackage{tabularx}
\usepackage{booktabs}

\usepackage{changes}

\usepackage{accents}
\usepackage{todonotes}

\newlist{challenge}{enumerate}{1}
\setlist[challenge]{label=(C\arabic*), ref=\textbf{S\arabic*}}

\usepackage[nolist,nohyperlinks]{acronym}

\usepackage[T1]{fontenc}

\title{Chemical-Timer: An Enabler of Early Tumor Localization in Complex Vascular Networks}

\author{
Anam Tahir,
Bastian Heinlein,
Ladan Khaloopour,
Kathrin Castiglione,
and Vahid Jamali \\
\thanks{Anam Tahir, Bastian Heinlein, Ladan Khaloopour, and Vahid Jamali are with the Resilient Communication Systems Group, Department of Electrical Engineering and Information Technology, Technical University of Darmstadt, 64283 Darmstadt, Germany (e-mail: vahid.jamali@tu-darmstadt.de).}
\thanks{Bastian Heinlein is also with the Institute for Digital Communications, Friedrich-Alexander-Universit\"at Erlangen-N\"urnberg (FAU), 91058 Erlangen,
Germany.}
\thanks{
Kathrin Castiglione is with the Institute of Bioprocess Engineering, Department of Chemical and Bioengineering, Friedrich-Alexander-Universit\"at Erlangen-N\"urnberg (FAU), 91052 Erlangen, Germany.
}
\thanks{This work was funded in part by the German Federal Ministry of Research,
Technology and Space (BMFTR) through Project Internet of Bio-Nano-
Things (IoBNT) under grant numbers 16KIS1992 and 16KIS1987, and by the Deutsche Forschungsgemeinschaft (DFG, German Research Foundation) – GRK 2950 – Project-ID 509922606.}
}

\begin{document}

\maketitle

\begin{acronym}
  \acro{MC}[MC]{Molecular Communication}
\end{acronym}

\begin{abstract}
Early tumor detection and localization remain challenging
because tumor-associated biomarkers are often present at low
concentrations in blood samples collected downstream of the
tumor, and their measured concentrations provide limited
information about the tumor's location. Localization becomes
particularly challenging in complex vascular networks, where
branching and reconverging vessels create multiple propagation
paths between potential tumor locations and a downstream
receiver.
In this paper, we propose the concept of active tumor localization using \textit{chemical-timer (CT) agents}, which not only respond to exposure to an acidic tumor microenvironment, as in bistable-activation, but also encode the elapsed time since that exposure in their internal chemical state. This additional temporal information can be exploited to infer the tumor location from downstream measurements. The chemical-timer agents studied in this paper are based on pH-responsive polymersomes containing encapsulated seminaphthorhodafluor (SNARF) molecules.
When a polymersome traverses an acidic tumor environment, proton influx changes its lumen proton concentration and shifts the SNARF protonation state. After the polymersome leaves the tumor region, its lumen state gradually relaxes toward the physiological baseline. This recovery process acts as a chemical-timer that encodes the elapsed transport time since tumor exposure. We develop an end-to-end model that captures polymersome activation, lumen proton dynamics, SNARF fluorescence emission, advection–diffusion transport through complex vascular networks, and finite-window receiver sampling. The receiver then measures the aggregate fluorescence of polymersomes arriving during successive observations.
Numerical evaluations demonstrate accurate tumor-to-Rx distance estimation in a single-path network and approximately $98\%$ vessel-identification accuracy in a synthetic $21$-vessel network at a reference SNR of $10$ dB. Also, compared with bistable-activation, chemical-timers resolve ambiguities between vessels traversed by identical sets of propagation paths and enable intra-vessel localization. Finally, we identify the key limiting factors in the proposed localization concept to be the chemical-memory decay, overlapping path signatures, and receiver noise.
\end{abstract}

\begin{IEEEkeywords}
Molecular communication, chemical timers, tumor localization, vascular networks, polymersomes, SNARF.
\end{IEEEkeywords}

\section{Introduction}
\label{sect:introduction}

Early tumor detection and localization have received considerable attention in the molecular communication (MC) literature due to their importance for health monitoring and targeted drug delivery \cite{felicetti:applications_molecular_communications_medicine,Mosayebi2019,gitlin2022increased}. While tumor-associated biomarkers can indicate disease presence, their concentrations in blood are often very low, particularly at early stages, and decrease further through dilution and dispersion \cite{di2026early}. Moreover, tumors release biomarkers continuously at generally unknown rates \cite{hori2011mathematical,lutz2008cancer}. Hence, a tumor does not naturally provide a temporal reference signal from which its location can be inferred.
This limits the direct applicability of conventional MC source-localization methods, which typically infer the position of an impulsive molecular transmitter from the temporal characteristics of the received signal \cite{Zabini2025,Kumar2023,turan2018transmitter}.

A promising alternative is to employ active sensing agents that circulate through the cardiovascular system and respond locally when they encounter the tumor microenvironment, where tumor-associated signatures are considerably stronger. Such active sensing has previously been proposed for abnormality detection \cite{Mosayebi2019,varshney2019abnormality}. In bistable-activation (BA) architectures, sensing agents switch to a persistent activated state upon encountering an anomaly, which allows a downstream receiver to detect tumor exposure. In vascular networks, the resulting activation patterns may also provide coarse location information by identifying the affected propagation paths. However, BA can, in general, not distinguish different tumor positions within the same vessel and may also fail to distinguish vessels traversed by identical sets of propagation paths. Thus, BA does not retain information about the elapsed time since tumor exposure, limiting its spatial localization capability.

In this paper, we introduce \emph{chemical-timer (CT) agents}, whose internal chemical state is perturbed by tumor exposure and subsequently evolves with the elapsed time since that exposure. Hence, the observed state provides a chemical memory of the post-tumor travel time, which can be combined with a vascular transport model to infer the tumor location.
The chemical-timers (CTs) considered in this work are pH-responsive polymersomes containing encapsulated seminaphthorhodafluor (SNARF) molecules \cite{spyrogianni2021optimization,thermofisher_snarf_2003, buckler1990application}. When a polymersome traverses an acidic tumor microenvironment, proton influx alters the pH of its lumen, i.e., the aqueous interior enclosed by the membrane. This change shifts the protonation equilibrium of the encapsulated SNARF molecules, and as a result modifies their fluorescence emission. After tumor exit, the internal state gradually relaxes toward its physiological baseline; hence, the fluorescence statistically encodes the elapsed recovery time.
The receiver then samples the aggregate fluorescence of the injected polymersomes arriving within successive observation windows. Since this fluorescence depends on both vascular transport and the post-tumor chemical state, localization can be formulated as an inverse problem that maps candidate tumor locations to predicted fluorescence-time signatures. 

The main contributions of this paper are as follows:
\begin{itemize}

\item \textbf{CT modeling:} We develop an end-to-end model for SNARF-loaded pH-responsive polymersomes that captures tumor-induced activation, post-tumor chemical recovery, vascular transport, and fluorescence readout. The resulting joint propagation-time and chemical-state model characterizes how tumor-location information is encoded in the received fluorescence signal.

\item \textbf{Tumor localization algorithm:} We formulate CT-based tumor localization as an inverse estimation problem. To first gain insight into the localization mechanism, we consider the single-path case and estimate the downstream tumor-to-Rx distance. We then extend the approach to multi-path networks, where the tumor-bearing vessel and its intra-vessel location are jointly inferred from the received fluorescence-time signature.

\item \textbf{Numerical evaluations:} We numerically validate the developed models and the localization performance in single- and multi-path vascular networks, and demonstrate distinguishable location-dependent CT signatures and characterize key factors that govern localization accuracy.

\end{itemize}

We note that time-dependent sensor states have also been considered for abnormality localization in \cite{khaloopour2021theoretical}, where the molecular storage of the sensors replenishes after activation, to allow a fusion center to infer elapsed time from individual storage-level measurements. In contrast, our approach exploits reversible pH-dependent chemical dynamics and enables tumor localization in dispersive multi-path vascular networks using aggregate fluorescence observations.

The remainder of this paper is organized as follows. Section \ref{sec:system_model} presents the system model and the underlying assumptions. Section \ref{sect:activation_model} develops the polymersome activation and recovery model. Section \ref{sect:network_model} describes the vascular network propagation model. Section \ref{sect:readout_model} derives the receiver readout model. Section \ref{sect:localization} formulates tumor localization using CTs. Section \ref{sect:evaluations} presents the numerical evaluations, and Section \ref{sect:conclusion} concludes the paper.

\section{System Overview}
\label{sec:system_model}

\begin{figure}
    \centering
    \includegraphics[width=0.99\linewidth]{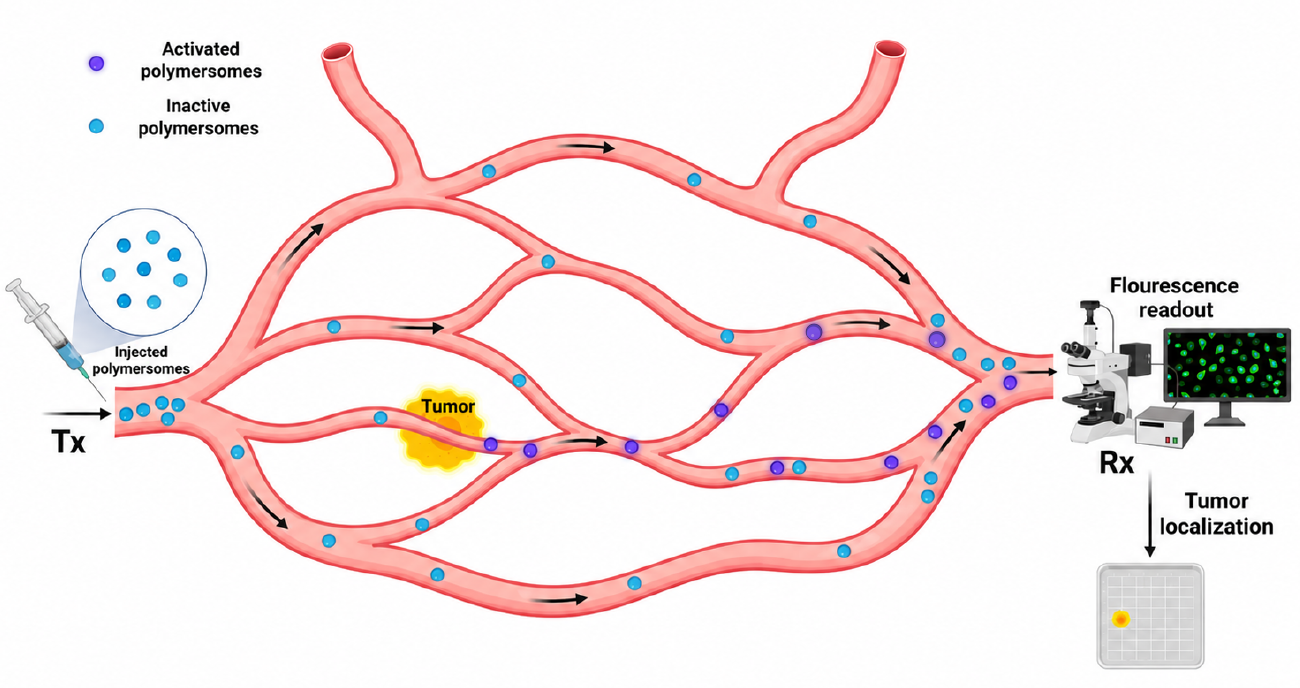}
    \caption{Illustration of the proposed CT-based tumor localization from an MC system perspective. The Tx injects \(N_{\mathrm{Tx}}\) pH-responsive polymersomes into the vascular network. Polymersomes that traverse the tumor-bearing vessel are exposed to the acidic tumor microenvironment and undergo pH-sensitive activation, whereas polymersomes propagating along non-tumor paths remain in their baseline (inactive) state. After leaving the tumor region, the activated polymersomes gradually recover toward physiological conditions while being transported downstream, and hence encode the elapsed post-tumor travel time in their fluorescence state. At the Rx, the aggregate fluorescence of the arriving activated and inactive polymersome populations is measured over successive observation windows. The resulting fluorescence-time trace is then used to infer the tumor-bearing vessel and the tumor location within the vascular network. 
    Figure created in \url{https://BioRender.com}.
    }
    \label{fig:system_model}
\end{figure}

We consider the problem of tumor localization using active sensing agents from an MC perspective, as illustrated in Fig. \ref{fig:system_model}.
A transmitter (Tx) injects $N_{\mathrm{Tx}}$ sensing agents\footnote{In this paper, we use the terms polymersomes and agents interchangeably.} into a vascular network. The agents propagate through the network and may become activated upon passing through a tumor region. A subset of the activated and non-activated polymersomes eventually arrives at a downstream receiver (Rx), where their aggregate fluorescence is measured over successive observation windows. The resulting aggregate time-series signal is then used to infer the tumor location.
We consider two scenarios: a simple network with a single Tx-to-Rx path and a complex network with multiple branching and reconverging paths. In the single-path case, the tumor location is fully described by the downstream tumor-to-Rx distance. 
In the multi-path case, the tumor-bearing vessel determines which paths carry tumor-exposed polymersomes, while the tumor position within that vessel determines the corresponding path-dependent distances to the Rx.
A formal definition of \textit{chemical-timers} is provided below:

\medskip
\noindent\textbf{Definition 1 (Chemical-timer).}
\emph{A chemical-timer is a chemically responsive agent whose internal state is altered by a triggering event and subsequently evolves in a statistically reproducible manner with elapsed time. A measurable output derived from this state retains temporal information about when the triggering event occurred. 
Within its intended operating interval, the measurable timer output varies, on average, one-to-one with elapsed time, which allows the
elapsed time since the triggering event to be inferred from the observed
state.}

\subsection{Component-Level System Description}
We start by describing the key properties of the main components of our system model, namely the polymersome agent, the SNARF molecules inside the agent, and the Rx.

\begin{figure}
    \centering
    \includegraphics[width=0.99\linewidth]{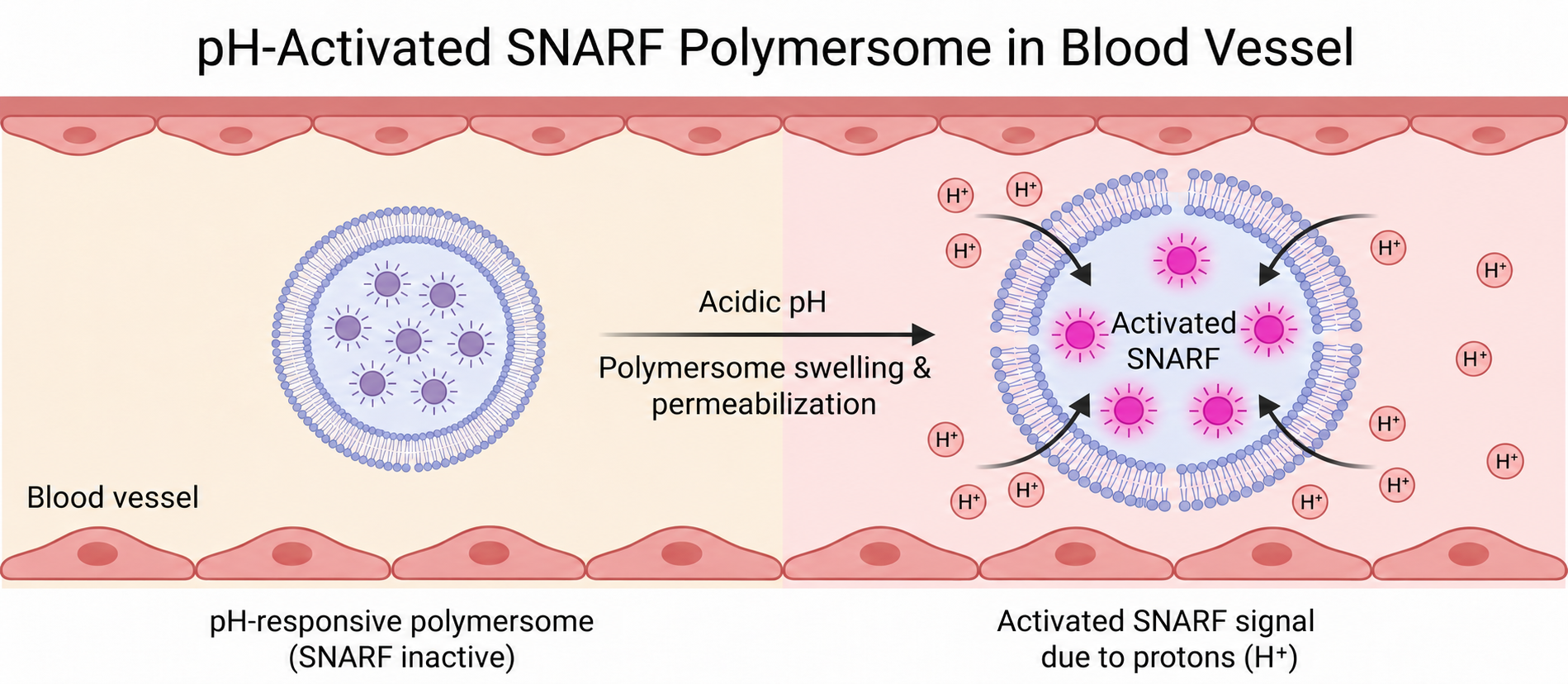}
\caption{
pH-sensitive activation of a SNARF-loaded polymersome in a blood vessel. Exposure to the acidic tumor environment increases membrane permeability, promotes proton influx into the lumen, and shifts the SNARF protonation equilibrium toward a higher protonated fraction. 
Figure created in \url{https://BioRender.com}.}
    \label{fig:polymersome_activation}
\end{figure}

\paragraph{Polymersome Agents}
We consider pH-responsive polymersomes bearing ionizable functional groups \cite{levine2008polymersomes}. 
Changes in the external pH, denoted by $\mathrm{pH}_\mathrm{e}$, modify the protonation state of these groups, disrupt the membrane hydrophilic--hydrophobic balance, and increase permeability \cite{khan2023ph}. This enhanced permeability allows small ions, particularly protons, which define the pH value, to enter the polymersome lumen and equilibrate with the surrounding medium, see Fig. \ref{fig:polymersome_activation}.
The polymersomes propagate through the network and retain a pH-dependent internal optical state that is read out optically downstream by the receiver.
For this work, PEGylated polymersomes, such as PEG-b-PDPA \cite{gumz2017fine,japir2020membrane,li2017self}, could provide a suitable platform for long-circulating pH-responsive carriers, as PEGylation can 
reduce recognition and clearance by the immune system \cite{shi2022pegylate}.

\paragraph{SNARF Molecules}
SNARF dyes constitute a family of
fluorescent pH indicators widely used for intracellular and
extracellular pH sensing
\cite{thermofisher_snarf_2003,buckler1990application,brasselet2000fluorescence}.
Different SNARF derivatives exhibit distinct chemical
substituents and pH-dependent fluorescence properties.
In this work, we consider SNARF-5F 5-(and-6)-carboxylic
acid (hereafter carboxy-SNARF-5F), which contains an
additional ionizable carboxyl group that favors dye
retention in aqueous compartments \cite{jo2017vivo}.
Its sensing mechanism relies on the pH-dependent
protonation equilibrium of the fluorescent chromophore,
which we model using protonated and deprotonated states,
denoted by $\mathsf{SH}$ and $\mathsf{S^{-}}$, respectively.
These states exhibit distinct emission spectra under
optical excitation, with typical emission maxima around
$\lambda_{\mathrm{em}}^{\mathrm H}\approx 580\,\mathrm{nm}$
for the protonated form and
$\lambda_{\mathrm{em}}^{\mathrm D}\approx 640\,\mathrm{nm}$
for the deprotonated form
\cite{thermofisher_snarf_2003,brasselet2000fluorescence}.

The proposed CT concept is not restricted
to SNARF. Other pH-sensitive fluorescent indicators,
such as pyranine (HPTS) and the genetically encoded
fluorescent protein pHluorin2, could also serve as
optical reporters of the polymersome lumen pH
\cite{spyrogianni2021optimization,mahon2011phluorin2}.
In particular, pyranine has already been experimentally
encapsulated in polymersomes for pH-sensitive
fluorescence measurements \cite{spyrogianni2021optimization}.
Since the temporal information is encoded in the
gradual recovery of the lumen proton concentration,
alternative indicators could be employed with
appropriate calibration of their pH-dependent
fluorescence response and corresponding adaptations
to the optical Rx.

\paragraph{Receiver}
The Rx is positioned downstream of the tumor 
and is modeled
as a passive, non-absorbing flow-through optical
detector that does not remove or chemically modify
the polymersomes.
Each polymersome contributes one effective fluorescence
measurement during its passage through a sufficiently
short observation region.
The Rx excites the encapsulated SNARF molecules at
a fixed wavelength $\lambda_{\mathrm{ex}}=488\,\mathrm{nm}$
and measures the aggregate fluorescence emission
at $\lambda_0=580\,\mathrm{nm}$ over successive
observation windows
\cite{thermofisher_snarf_2003,wiederschain2011molecular}.
The observed fluorescence is modeled as a
superposition of the protonated and deprotonated
SNARF emission spectra, weighted by their
pH-dependent molecular fractions.
Therefore it provides an optical signature of
the polymersome lumen pH, which serves as the
observable CT signal for tumor
localization.
Future work will consider multi-wavelength
or ratiometric fluorescence readout at the Rx.

\subsection{System Model Assumptions}
Below, we list the key assumptions made in this paper.
\begin{enumerate}[label=A\arabic*), ref=A\arabic*]
    \item \label{itm:A1} The tumor region is assumed to occupy a finite effective axial segment
$\mathcal{X}_{\mathrm{tum},i}$ of length $M_{\mathrm{tum},i}$ within a single
vessel, $V_i$. Within this segment, $pH_\mathrm e$ is approximated as
spatially uniform and equal to $pH_{\mathrm T}$. This lumped representation replaces
the heterogeneous tumor acidity and spatial extent observed in vivo by an
effective tumor segment characterized by $M_{\mathrm{tum}}$ and  $pH_{\mathrm T}$ \cite{thistlethwaite1985ph, tang2020noninvasive}.
Spatial variations in tumor acidity are left for future work.
    
\item \label{itm:A3} The carboxy-SNARF-5F molecules are assumed to remain
encapsulated within the polymersome throughout the
considered transport and observation intervals.
The predominantly ionized carboxyl group is expected to
reduce passive partitioning of the dye into the membrane.
Hence we neglect dye leakage, including during
tumor-induced changes in membrane permeability.
This assumption requires experimental validation for
the selected polymersome membrane.

    \item \label{itm:A4} The tumor environment considered is mildly acidic, as is typical during early tumor stages \cite{boedtkjer2020acidic}. Accordingly, membrane and SNARF protonation are expected to occur in a partially protonated regime near their effective transition ranges. 
    We model these responses using Henderson--Hasselbalch-type equilibrium relations, since proton binding and unbinding reactions are fast relative to changes in the environmental pH, and the protonated fractions can be treated as local-equilibrium functions of the instantaneous proton concentration \cite{rasouli2020generalized, chen2010synthesis}.
    \item \label{itm:A6}The polymersomes do not fully disassemble in the mildly acidic tumor environment. Instead, acid exposure causes a reversible increase in membrane permeability, e.g., through swelling \cite{gumz2017fine,japir2020membrane}. 
    This is a reasonable assumption for most practical scenarios, where the tumor region is mildly acidic with an extracellular pH typically around $6.5$ \cite{hirata2024tumor, webb2011dysregulated}.
    \item \label{itm:A7} 
    The protonation and deprotonation of SNARF molecules are assumed to be sufficiently fast to remain in local equilibrium with the polymersome lumen pH. Proton binding to SNARF and other intraluminal species is not explicitly modeled but is accounted for phenomenologically through the effective proton-equilibration parameters. A detailed description of the coupled membrane transport and intraluminal buffering dynamics is beyond the scope of this work.
\item \label{itm:A8}
For tractability, we assume that tumor-induced changes
in the extracellular pH and the chemical state of the
polymersomes do not affect their vascular transport
parameters, such as, the prescribed vessel flow velocity
and effective axial dispersion coefficient. Similar transport assumptions have been
adopted in \cite{Mosayebi2019, varshney2019abnormality}.
     \item \label{itm:A9}
The CT is assumed to operate in an activation-saturation regime. Specifically, the polymersome activation dynamics are assumed to be sufficiently fast relative to the effective exposure time within the acidic tumor region such that the lumen proton concentration and SNARF protonation state approach their corresponding tumor-induced equilibrium values before tumor exit. Consequently, moderate variations in tumor residence time have a negligible effect on the chemical state at tumor exit. Therefore, tumor exposure approximately initializes activated polymersomes to the same reproducible tumor-equilibrium chemical state. The tumor encounter is modeled as a single traversal of the effective acidic segment; stochastic recrossing of its boundaries due to axial diffusion is neglected, which is expected to be a minor effect in the advection-dominated transport regime considered here.
\item \label{itm:A10} For tumor-exposed polymersomes, the extracellular-pH exposure after tumor exit is approximated by a common reference history parameterized by the elapsed time since each polymersome leaves the tumor. At a given elapsed time, this reference exposure is assumed independent of the tumor-bearing vessel, the tumor-exit position, and the subsequent vascular path. Trajectory-dependent variations in environmental exposure are neglected when calculating the chemical-state dynamics, but stochastic vascular propagation times are retained.
\end{enumerate}

In summary, the main focus of this work is on modeling the CT for pH-sensitive SNARF-encapsulated polymersomes and then using it for tumor localization.

\section{Activation Model}
\label{sect:activation_model}

In this section, we model the chemical-state dynamics
of a single SNARF-loaded polymersome, as also illustrated in
Fig.~\ref{fig:polymersome_activation}. 
The extension to total transmitted polymersomes, $N_{\mathrm{Tx}}$, is performed later through an average-behavior formulation at the propagation and readout stages.

Throughout the chemical model, \(\mathrm{pH}_\mathrm e(t)\) denotes the external (environmental) pH experienced along the trajectory of the considered polymersome, with the polymersome index omitted for notational simplicity.
And the external proton concentration, $ C_{\mathrm{H,e}}(t)$, at time $t$ can be expressed in terms of the external $\mathrm{pH}_{\mathrm{e}}(t)$ as 
\begin{align}
     C_{\mathrm{H,e}}(t) = [\mathsf{H^+}]_\mathrm e(t) = 10^{-\mathrm{pH}_{\mathrm{e}}(t)},
    \label{eq:conc_and_ph}
\end{align}
where $[\cdot]_\mathrm e$ represents concentration of the external environment \cite{atkins2014physical, buck2002measurement}. The internal lumen proton concentration is similarly $ C_{\mathrm{H,i}}(t)=10^{-\mathrm{pH}_{\mathrm{i}}(t)}$.
Thus, $C_{\mathrm{H,e}}(t)$ and $\mathrm{pH}_{\mathrm{e}}(t)$ provide equivalent
representations of extracellular acidity, and either is
used in the following depending on convenience.

\subsection{Lumen Proton Concentration Model}
\label{subsec:lumen_proton_balance}
The polymersome is modeled as a sphere with membrane area $A$ and lumen volume $V$ \cite{discher2002polymer, lipowsky1995structure}.
We model the evolution of its lumen pH, \(\mathrm{pH}_{\mathrm{i}}(t)\), under Assumption \ref{itm:A7}, as a function of the external pH, \(\mathrm{pH}_{\mathrm{e}}(t)\), the polymersome membrane permeability, and the proton flux across the polymersome membrane.
The pH-responsive polymersome membrane contains ionizable functional groups that can reversibly bind protons. The protonation reaction of a generic membrane group is modeled as
\begin{align}
     \mathsf{Q}^- + \mathsf{H}^+
     \xrightleftharpoons[\mathrm k_{\mathrm{off},\mathsf{Q}}]{\mathrm k_{\mathrm{on},\mathsf{Q}}}
     \mathsf{QH},
    \label{eq:membrane_protonation_deprotonation}
\end{align}
where \(\mathsf{Q}^-\) and \(\mathsf{QH}\) denote the deprotonated and protonated membrane functional groups, respectively, and \(\mathrm k_{\mathrm{on},\mathsf{Q}}\) and \(\mathrm k_{\mathrm{off},\mathsf{Q}}\) are the protonation and deprotonation rate constants \cite{cantor1980biophysical}.
Under local equilibrium and Assumption \ref{itm:A4}, the Henderson--Hasselbalch relation gives the ratio between deprotonated and protonated membrane groups as \cite{onufriev2001novel}
\begin{align}
    \frac{[\mathsf{Q}^-]}{[\mathsf{QH}]}
    =
    10^{\mathrm{pH}_{\mathrm{e}}-\mathrm{pK}_{\mathrm{a},\mathsf{Q}}},
    \label{eq:membrane_hh_ratio}
\end{align}
where $\mathrm{pK}_{\mathrm{a},\mathsf{Q}}
    =
    -\log_{10}\!\left(
    \frac{\mathrm k_{\mathrm{off},\mathsf{Q}}}{\mathrm k_{\mathrm{on},\mathsf{Q}}}
    \right)$ 
denotes the external pH at which half of the membrane groups are protonated.
The protonated membrane fraction is given as
\begin{align}
    \eta(t)
    =
    \frac{[\mathsf{QH}](t)}{[\mathsf{QH}](t)+[\mathsf{Q}^-](t)}
    =
    \frac{1}{1+10^{\mathrm{pH}_{\mathrm{e}}(t)-\mathrm{pK}_{\mathrm{a},\mathsf{Q}}}}.
    \label{eq:protonated_fraction}
\end{align}
As a result, \(\eta=0.5\) when \(\mathrm{pH}_{\mathrm{e}}(t)=\mathrm{pK}_{\mathrm{a},\mathsf{Q}}\), while \(\eta(t)\rightarrow 1\) as the environment becomes more acidic and \(\eta(t)\rightarrow 0\) as it becomes more basic. 
In pH-responsive polymersomes, this increase in membrane protonation can modify charge density, hydration, chain conformation, permeability, or swelling \cite{al2024ph,hwang2024crosslinking}. 
We assume that this response is reversible and does not lead to complete vesicle disassembly (Assumption \ref{itm:A6}).

The governing equation for the lumen proton concentration of a SNARF-loaded polymersome, $ C_{\mathrm{H,i}}(t)$, exposed to a time-varying extracellular $\mathrm{pH}_{\mathrm{e}}(t)$, given Assumption \ref{itm:A7}, can be written as
\begin{align}
    \frac{\mathrm d C_{\mathrm{H,i}}(t)}{\mathrm dt}
    =&
    \frac{A}{V}\mathcal J_{\mathrm{H}}(t)
\end{align}
where $\mathcal J_{\mathrm{H(t)}} = \beta_{\mathrm{H}}(\mathrm{pH}_{\mathrm{e}}(t))(C_{\mathrm{H,e}}(t)- C_{\mathrm{H,i}}(t))$, 
is the effective proton-equilibration flux governing changes in the free lumen proton concentration \cite{miller2020probing, harris2024statistical}. The pH-dependent coefficient \(\beta_{\mathrm{H}}(\mathrm{pH}_{\mathrm{e}}(t))\) 
accounts for membrane transport properties  (thickness, partitioning, and diffusivity) and, under Assumption \ref{itm:A7}, unresolved intraluminal buffering effects. \footnote{We sometimes write $\beta_{\mathrm{H}}(\mathrm{pH}_{\mathrm{e}}(t))$ as $\beta_{\mathrm{H}}(t)$ for notational simplicity.}

Following the reported acidification-induced protonation of tertiary amines and the experimentally observed pH-dependent proton permeability of polymersomes \cite{zhu2023recent, rosso2024evaluation, de2023role}, 
we model the effective proton-equilibration coefficient as a bounded monotonic function of the membrane protonated fraction, $\eta(t)$,
\begin{align}
    \beta_{\mathrm{H}}(\mathrm{pH}_{\mathrm{e}}(t)) = B_{\min} + (B_{\max}-B_{\min})\eta(t),
\end{align}
where $B_{\min}$ and $B_{\max}$  denote the minimum and maximum effective proton-equilibration coefficients, respectively. 
Using 
Eq.~\eqref{eq:protonated_fraction}, the membranes' proton permeability becomes
\begin{align}
    \beta_{\mathrm{H}}(\mathrm{pH}_{\mathrm{e}}(t)) = B_{\min} + \frac{B_{\max}-B_{\min}}{1+10^{\mathrm{pH}_{\mathrm{e}}(t)-\mathrm{pK}_{\mathrm{a},\mathsf{Q}}}}.
    \label{eq:permeability_theta}
\end{align} 
In very basic environments, $\eta \rightarrow 0$, so permeability is minimum, $\beta_{\mathrm{H}}=B_{\min}$, and as $\eta \rightarrow 1$ in acidic environments,  $\beta_H \rightarrow B_{\max}$.
The final chemical model is then written as 
\begin{align}
    \frac{\mathrm dC_{\mathrm{H,i}}(t)}{\mathrm dt}
\frac{A}{V}\beta_{\mathrm{H}}(\mathrm{pH}_{\mathrm{e}}(t))(C_{\mathrm{H,e}}(t) - C_{\mathrm{H,i}}(t)).
    \label{eq:unbuffered_chi_dynamics}
\end{align}

During tumor exposure and before concentration equilibrium is reached, $C_{\mathrm{H,e}}>C_{\mathrm{H,i}}$, which causes proton influx and lumen acidification. 
After the polymersome leaves the tumor region, the external pH gradually recovers toward its physiological value, which reduces \(C_{\mathrm{H,e}}\) and causes \(C_{\mathrm{H,i}}\) to relax toward the physiological baseline.
Once the solution to Eq. \eqref{eq:unbuffered_chi_dynamics} is obtained, the corresponding lumen pH is approximated as
\begin{align}
\mathrm{pH}_\mathrm{i}(t)
=
-\log_{10} C_{\mathrm{H,i}}(t).
\label{eq:lumen_ph_from_proton_concentration}
\end{align}

\paragraph*{Solution of the lumen proton dynamics} Let us define the time-dependent proton-exchange rate as
\begin{align}
    k_\mathrm{H}(t)
    &\triangleq
    \frac{A}{V}\beta_\mathrm{H}\left(\mathrm{pH}_\mathrm{e}(t)\right).
    \label{eq:proton_exchange_rate}
\end{align}

Note that the activation-saturation regime in Assumption~\ref{itm:A9} can be regarded as a CT design condition. For a given physiological tumor-exposure time, sufficiently rapid activation can be achieved by engineering the effective proton-exchange rate \(k_\mathrm H(t)\), which depends on the polymersome surface-to-volume ratio \(A/V\) and the pH-dependent membrane permeability \(\beta_\mathrm H(\mathrm{pH}_e)\). 
In particular, pH-responsive polymersome membranes have been shown to exhibit enhanced permeability under acidic conditions, with tunable pH-dependent responses \cite{japir2020membrane,gumz2017fine}. In our model, this behavior is captured by the permeability bounds \(B_{\min}\) and \(B_{\max}\), with \(\mathrm{pK}_{\mathrm{a},\mathsf{Q}}\) controlling the pH sensitivity. These parameters can be designed to promote rapid activation under acidic tumor conditions while maintaining slower recovery at physiological pH.
\begin{figure}
    \centering
    \includegraphics[width=0.99\linewidth]{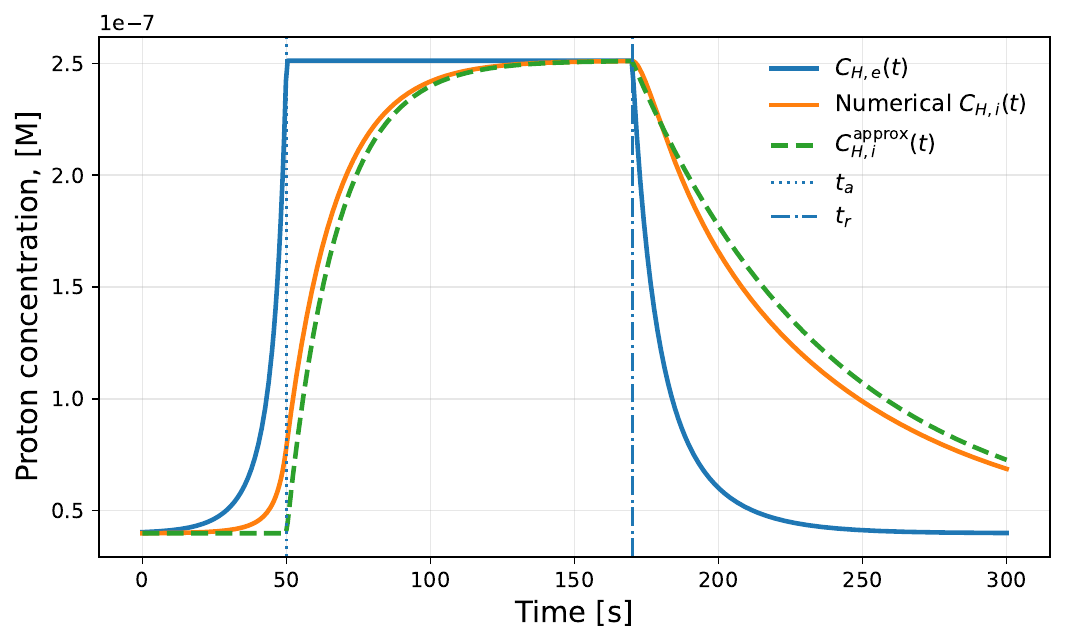}
\caption{
Comparison of the lumen proton concentration $C_{\mathrm{H,i}}(t)$ obtained
from the time-varying external-pH model with its piecewise
closed-form approximation $C_{\mathrm{H,i}}^{\mathrm{approx}}(t)$.
The external proton concentration $C_{\mathrm{H,e}}(t)$ follows the
time-varying reference external-pH exposure $\mathrm{pH}_\mathrm e(t)$ near tumor entry $t_\mathrm a$ and
tumor exit $t_\mathrm r$, whereas the approximation assumes piecewise-constant
physiological and tumor pH values. During the tumor-exposure interval,
the lumen state approaches the tumor-induced equilibrium and is
effectively saturated at $t_\mathrm r$. Differences between the two lumen
trajectories arise primarily during the transition regions around
$t_\mathrm a$ and $t_\mathrm r$.
}
    \label{fig:Chi_approx}
\end{figure}

Then, Eq.~\eqref{eq:unbuffered_chi_dynamics} can be written as
\begin{align}
    \frac{\mathrm dC_\mathrm{H,i}(t)}{\mathrm dt}
    +
    k_\mathrm H(t)C_\mathrm{H,i}(t)
    =
    k_\mathrm H(t)C_\mathrm{H,e}(t).
    \label{eq:unbuffered_chi_linear_ode}
\end{align}

For an arbitrary reference time \(t_0\), at which the lumen proton concentration is \(C_{\mathrm H,i}(t_0)=C_{\mathrm H,i}^0\), 
the solution of Eq.~\eqref{eq:unbuffered_chi_linear_ode} is 
\begin{align}
    C_{\mathrm{H,i}}(t)
    &=
    \exp\!\left[-\Lambda_\mathrm H(t,t_0)\right]C_{\mathrm{H,i}}^{0}
    \nonumber\\
    &\quad+
    \int_{t_0}^{t}
    \exp\!\left[-\Lambda_\mathrm H(t,\zeta)\right]
    k_\mathrm H(\zeta)C_{\mathrm{H,e}}(\zeta)\,\mathrm d\zeta,
    \quad t\geq t_0,
    \label{eq:unbuffered_chi_general_solution}
\end{align}
where $\Lambda_\mathrm H(t,\zeta)=\int_\zeta^t k_\mathrm H(u)\,\mathrm du$ denotes the accumulated rate, and $\exp[\Lambda_\mathrm H(t,\zeta)]$ is the integrating factor \cite{hale2009ordinary}.
The contribution of the extracellular proton concentration encountered at time $\zeta$ to the lumen state at a later time $t$ is weighted by $k_\mathrm H(\zeta)\exp\!\left[-\Lambda_\mathrm H(t,\zeta)\right]$ where $k_\mathrm H(\zeta)$ characterizes the instantaneous proton-exchange rate and $\exp\!\left[-\Lambda_\mathrm H(t,\zeta)\right]$ accounts for the subsequent attenuation of that contribution. Thus, the lumen proton concentration retains a weighted memory of the extracellular proton-concentration history encountered by the polymersome.

For a time interval over which the extracellular pH is constant, i.e.,
\begin{align}
    \mathrm{pH}_\mathrm e(t)=\overline{\mathrm{pH}}_\mathrm e,
\end{align}
both the external proton concentration and the proton-exchange rate are constant:
\begin{align}
    \overline{C}_{\mathrm{H,e}}
    &=
    10^{-\overline{\mathrm{pH}}_\mathrm e},
    \label{eq:piecewise_C}
    \\
    \overline{k}_\mathrm H
    &=
    \frac{A}{V}\beta_\mathrm H(\overline{\mathrm{pH}}_\mathrm e).
    \label{eq:piecewise_rate}
\end{align}
Consequently, the solution to Eq.~\eqref{eq:unbuffered_chi_linear_ode} reduces to
\begin{align}
    C_{\mathrm{H,i}}(t)
    =
    \overline{C}_{\mathrm{H,e}}
    +
    \left[
        C_{\mathrm{H,i}}^0-\overline{C}_{\mathrm{H,e}}
    \right]
    \exp\!\left[-\overline{k}_\mathrm H(t-t_0)\right].
    \label{eq:unbuffered_chi_constant_phe_solution}
\end{align}
Here, \(t_0\) denotes the beginning of the constant-\(\mathrm{pH}_\mathrm e\) interval under consideration. 
For the piecewise-constant approximation considered below, \(t_0=t_\mathrm a\) for the tumor-exposure interval and \(t_0=t_\mathrm r\) for the post-tumor physiological interval.
Fig.~\ref{fig:Chi_approx} confirms that the numerical
solution of Eq.~\eqref{eq:unbuffered_chi_dynamics} is well-approximated by the piecewise-constant
formulation obtained using Eq.~\eqref{eq:unbuffered_chi_constant_phe_solution}.

\subsection{SNARF Protonation and Optical Reporting}
\label{subsec:snarf_buffered_dynamics}

The encapsulated carboxy-SNARF-5F molecules serve as
optical reporters of the lumen pH. Consistent with
Assumption \ref{itm:A3}, the carboxyl group is assumed to remain
deprotonated over the considered pH range of $6.6$--$7.4$
\cite{hunter2005application,thermofisher_snarf_2003}.
We therefore model only the protonation equilibrium
of the SNARF chromophore governing its fluorescence
response, described by the reversible reaction
\begin{align}
    \mathsf{S}^- + \mathsf{H}^+
    \xrightleftharpoons[\mathrm k_{\mathrm{off},\mathsf{S}}]{\mathrm k_{\mathrm{on},\mathsf{S}}}
    \mathsf{SH}.
    \label{eq:snarf_protonation_equilibrium}
\end{align}
where constants \(\mathrm k_{\mathrm{on},\mathsf{S}}\) and \(\mathrm k_{\mathrm{off},\mathsf{S}}\) are the protonation and deprotonation rates of SNARF, respectively \cite{cantor1980biophysical}.
Under the local-equilibrium assumption, Assumption \ref{itm:A4}, the fraction of protonated SNARF molecules is given as  \cite{onufriev2001novel, gauthier2020intra}
\begin{align}
    \alpha(t)
    =
    \frac{C_{\mathrm{H,i}}(t)}
    {C_{\mathrm{H,i}}(t)+10^{-\mathrm{pK}_{\mathrm a,\mathrm{S}}}},
    \label{eq:alpha_chi}
\end{align}
where $\mathrm{pK}_{\mathrm{a,S}}$ denotes the effective apparent
acid dissociation constant associated with the
fluorescence-controlling protonation equilibrium of
carboxy-SNARF-5F. 
Under Assumption \ref{itm:A7}, SNARF protonation is treated as an equilibrium function of the lumen proton concentration, while its buffering effects are incorporated into the effective proton-exchange parameters. As the lumen becomes more acidic, the protonated fraction \(\alpha(t)\) increases.

\section{Network Model}
\label{sect:network_model}

In this section, we model the propagation of polymersomes from Tx to Rx through a vascular network.

\begin{figure}
    \centering
    \includegraphics[width=\linewidth]{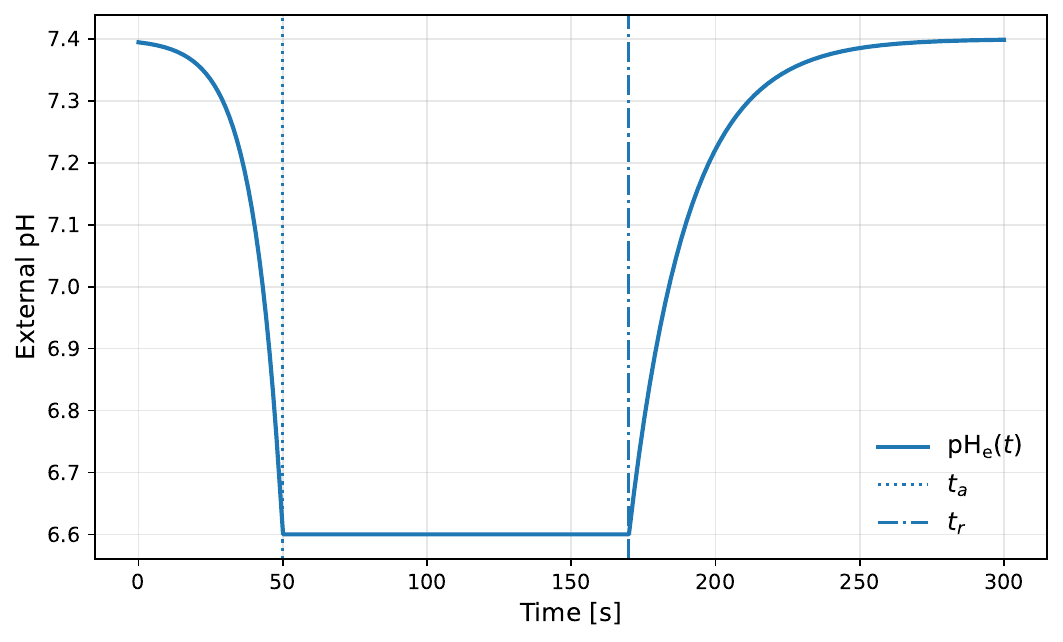}
    \caption{Reference external-pH exposure history along a representative polymersome trajectory.}
    \label{fig:external_ph_profile}
\end{figure}

\subsection{Reference Extracellular-pH Exposure}

Let $\mathbf{x}_{\gamma}(t)$ denote the spatial position of
polymersome $\gamma$ at time $t$. The extracellular pH
experienced along its trajectory is given by
\begin{equation}
\mathrm{pH}_{\mathrm e,\gamma}(t)
=
\mathrm{pH}_{\mathrm e}(\mathbf{x}_{\gamma}(t),t).
\end{equation}
For tumor-traversing polymersomes, let $t_{\mathrm a}$ and
$t_{\mathrm r}$ denote the tumor-entry and tumor-exit times,
respectively, which may differ among polymersomes due to
stochastic vascular propagation, discussed in
Section~\ref{sect:network_model}-C.
Rather than explicitly modeling the spatial pH distribution, we approximate the post-tumor
exposure by a common reference history that depends only
on the elapsed time since tumor exit,  Assumption~\ref{itm:A10}.
Omitting the polymersome index $\gamma$ for notational
simplicity, the extracellular pH experienced by a
tumor-traversing polymersome is modeled as
\begin{equation}
\mathrm{pH}_{\mathrm e}(t)=
\begin{cases}
\mathrm{pH}_\mathrm N +
(\mathrm{pH}_\mathrm T-\mathrm{pH}_\mathrm N)\Psi_\mathrm a(t;t_{\mathrm a}),
& t<t_{\mathrm a},\\[3pt]
\mathrm{pH}_\mathrm T,
& t_{\mathrm a}\leq t<t_{\mathrm r},\\[3pt]
\mathrm{pH}_\mathrm N +
(\mathrm{pH}_\mathrm T-\mathrm{pH}_\mathrm N)
{\Psi}_\mathrm e(t-t_{\mathrm r}),
& t\geq t_{\mathrm r},
\end{cases}
\label{eq:pHe_profile}
\end{equation}
where $\mathrm{pH}_\mathrm N$ and $\mathrm{pH}_\mathrm T$ denote
the physiological and acidic tumor pH values,
respectively, with $\mathrm{pH}_\mathrm T<\mathrm{pH}_\mathrm N$.
The dimensionless pre-entry transition function
$\Psi_\mathrm a(t;t_{\mathrm a})$ describes the gradual change
in the reference exposure as the polymersome
approaches the effective acidic tumor region,
satisfying
\begin{equation}
0\leq \Psi_\mathrm a(t;t_{\mathrm a})\leq 1,\qquad
\lim_{t\to t_{\mathrm a}^{-}}\Psi_a(t;t_{\mathrm a})=1.
\end{equation}
The dimensionless post-exit transition function
${\Psi}_\mathrm e(\tau)$ is defined in terms of
the elapsed post-tumor time
$\tau=t-t_{\mathrm r}\geq 0$ and satisfies
\begin{equation}
0\leq{\Psi}_\mathrm e(\tau)\leq 1,\qquad
{\Psi}_\mathrm e(0)=1,\qquad
\lim_{\tau\to\infty}{\Psi}_\mathrm e(\tau)=0.
\end{equation}
We consider a monotonically decreasing post-exit
transition function, so that the reference external
pH increases continuously from $\mathrm{pH}_\mathrm T$
toward $\mathrm{pH}_\mathrm N$.  An
example external pH profile over time is given in Fig. \ref{fig:external_ph_profile}.

Before tumor entry, the reference exposure gradually
approaches $\mathrm{pH}_\mathrm T$ from the physiological
value. During $t_{\mathrm a}\leq t<t_{\mathrm r}$, the
polymersome experiences the constant acidic pH
$\mathrm{pH}_\mathrm T$ within the effective tumor segment,
consistent with Assumption \ref{itm:A1}. After tumor exit,
the reference exposure gradually returns toward
physiological pH. By Assumption \ref{itm:A10}, the post-exit
function ${\Psi}_\mathrm e(\tau)$ and its
parameters are the same for all tumor-exposed
polymersomes, irrespective of the tumor-bearing
vessel, tumor-exit position, or downstream path.
This effective representation ensures analytical 
tractability while preserving the key localization 
mechanism. Although trajectory-dependent pH variations 
may affect quantitative localization performance, we 
expect our qualitative conclusions to remain valid as 
long as the chemical state retains its dependence on 
the elapsed time since tumor exit.

For polymersomes traveling along paths that do
not traverse the tumor-bearing vessel, the
environmental exposure is assumed to remain
at physiological pH, i.e.,
$\mathrm{pH}_{\mathrm e}(t)=\mathrm{pH}_\mathrm N$ throughout
propagation. 

\subsection{Path Characterization}

\begin{figure}
    \centering
    \includegraphics[width=0.99\linewidth]{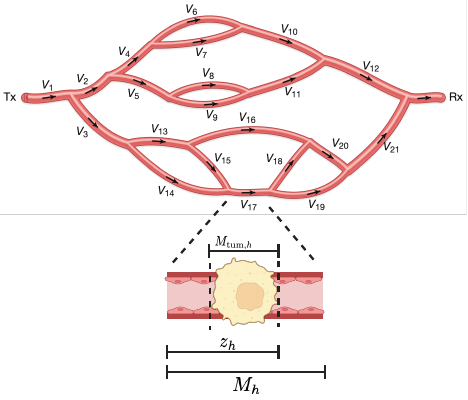}
\caption{
Directed vascular network used for the multi-path localization evaluations.
The Tx injects polymersomes into the network, and the Rx measures the aggregate downstream fluorescence signal.
The labeled vessel segments $V_1,\ldots,V_{21}$ constitute the candidate tumor-bearing vessels, and the arrows indicate the direction of flow.
A complete Tx-to-Rx propagation path consists of an ordered sequence of vessel segments; hence, a given vessel may be shared by multiple Tx-to-Rx paths.
The inset illustrates the tumor-location model for a candidate vessel $V_h$ of length $M_h$, where the tumor occupies a segment of length $M_{\mathrm{tum},h}$ and $z_h$ denotes the tumor-exit position measured from the upstream end of the vessel.
Figure created in \url{https://BioRender.com}.
}
    \label{fig:k_path_network_schematic}
\end{figure}

We model the Tx--Rx vascular network as a directed multi-graph composed of vessel segments, as illustrated in Fig.~\ref{fig:k_path_network_schematic}. Let
\begin{align}
    \mathcal{V}=\{V_1,V_2,\ldots,V_E\}
\end{align}
denote the set of vessels in the network. Each vessel $V_i$ connects an upstream source node to a downstream target node and is characterized by its length $M_i$, average flow velocity $v_i$, and effective axial dispersion coefficient $D_{\mathrm{eff},i}$.\footnote{As in the MIGHT model \cite{jakumeit2025mixture}, we assume that each network junction represents either a splitting or a merging event, but not both simultaneously.} Note that \(v_i\) and  \(D_{\mathrm{eff},i}\) are assumed constant along each vessel \(V_i\), but may differ across vessels.

To characterize the local flow routing, let $\mathcal{U}_i$ denote the set of vessels that directly precede $V_i$. We associate with $V_i$ the vector
\begin{align}
    \mathbf q_i
    =
    \left[
    q_{j\rightarrow i}
    \right]_{V_j\in\mathcal U_i},
    \label{eq:local_routing_vector}
\end{align}
where $q_{j\rightarrow i}$ denotes the probability that a polymersome leaving vessel $V_j$ enters vessel $V_i$. 
Hence, the dimension of $\mathbf q_i$ equals the number of vessels that can merge into $V_i$. 
For example, in Fig. \ref{fig:k_path_network_schematic}, for vessel $V_{12}$, the set of immediately preceding vessels is $\mathcal U_{12}=\{V_{10},V_{11}\}$, such that $\mathbf q_{12}=[\,q_{10\rightarrow 12},\,q_{11\rightarrow 12}\,]^{\mathsf T}$.
For an upstream splitting vessel $V_j$ connected to multiple outgoing vessels, the
corresponding local transition probabilities are normalized as
\begin{align}
    \sum_{i:\,V_j\rightarrow V_i}
    q_{j\rightarrow i}
    =1.
    \label{eq:local_routing_normalization}
\end{align}
For example, vessel $V_3$ splits into the two outgoing vessels $V_{13}$ and $V_{14}$, such that $q_{3\rightarrow13}+q_{3\rightarrow14}=1$.
At a merging junction, however, the incoming transition probabilities
are not normalized across the merging vessels. For example, since both
$V_{16}$ and $V_{18}$ lead into $V_{20}$,
$q_{16\rightarrow20}=q_{18\rightarrow20}=1$.
The relative probability of reaching $V_{20}$ through either upstream branch
is instead determined by the preceding splitting events along the
corresponding Tx--Rx paths.
The routing probabilities are determined by the vessel
flow rates, which depend on the network geometry and
pressure conditions, but are applied locally at each
junction, independently of the particular Tx--Rx path
under consideration.

Let $\mathcal K=\{1,\ldots,K\}$ denote the set of all
directed Tx--Rx paths. Each path $k$ is represented
by the ordered sequence of vessels
\begin{align}
\mathcal V_k
=
(V_{i_{k,1}},V_{i_{k,2}},\ldots,V_{i_{k,J_k}}).
\label{eq:path_sequence}
\end{align}
Here, $i_{k,j}\in\{1,\ldots,E\}$ denotes the index
of the $j$-th vessel traversed along path $k$,
and $J_k=|\mathcal V_k|$ denotes the number of
vessels in that path.

For a particular path $k$, the local transition probability from
$V_{i_{k,j-1}}$ to $V_{i_{k,j}}$ is given by the entry
$q_{i_{k,j-1}\rightarrow i_{k,j}}$ of $\mathbf q_{i_{k,j}}$. Consequently, assuming an initial Tx vessel, the probability that a polymersome follows path $k$ is
\begin{align}
    \pi_k
    =
    \prod_{j=2}^{J_k}
    q_{i_{k,j-1}\rightarrow i_{k,j}},
    \qquad
    \sum_{k=1}^{K}\pi_k=1,
    \label{eq:path_probability}
\end{align}
where the summation holds since all polymersomes injected
at the Tx are assumed to eventually reach the Rx through
one of the $K$ considered paths, without loss during transport.

Let $\mathcal S_k=\{V_{i_{k,j}}:j=1,\ldots,J_k\}$
denote the set of vessels belonging to path $k$.
If $V_i^*$ is the tumor-bearing vessel, only paths
containing $V_i^*$ carry the activated CT
state. The set of such paths is
\begin{align}
\mathcal K_{\mathrm{tumor}}
=
\{k\in\mathcal K:V_i^*\in\mathcal S_k\}.
\label{eq:k_tumor}
\end{align}

The complementary set $\mathcal{K}_{\mathrm{base}}=\{1,\ldots,K\}\setminus\mathcal{K}_{\mathrm{tumor}}$ contains the paths that do not encounter the tumor.
The corresponding path-dependent tumor-encounter indicator is 
\begin{align}
I_{\mathrm{enc},k}= \mathbf{1}\{k \in \mathcal{K}_{\mathrm{tumor}}\}.
\label{eq:k_tumor_I_enc}
\end{align} 
Thus, different candidate tumor-bearing vessels activate potentially different subsets of paths.

For a candidate tumor-bearing vessel $V_h$ of length $M_h$, we define
$M_{\mathrm{tum},h}\leq M_h$ as the effective axial length of the tumor
region within the vessel. The tumor position is parameterized by its exit
location $z_h$, measured from the upstream end of the candidate vessel $V_h$. See Fig. \ref{fig:k_path_network_schematic} for a visual representation. Hence, the tumor segment occupies the interval
\begin{align}
\mathcal X_{\mathrm{tum},h}(z_h)
=
[z_h-M_{\mathrm{tum},h},\,z_h].
\end{align}
Note that \(M_{\mathrm{tum},h}\) denotes the effective axial length of the acidic tumor region along vessel \(V_h\), rather than the physical tumor diameter. This length may vary across candidate vessels due to differences in vessel geometry and their intersection with the acidic region. 

A candidate tumor location, $\mathcal{L}_{\mathrm{tum}}$, is specified by
\begin{align}
\mathcal{L}_{\mathrm{tum}}
=
\left(V_h,z_h\right),
\qquad
z_h\in[M_{\mathrm{tum},h},M_h].
\label{eq:tumor_location_definition}
\end{align}
Under Assumptions \ref{itm:A8} and \ref{itm:A9}, tumor exposure leaves the transport parameters unchanged and initializes the timer to its saturated chemical state at \(z_h\).

The vessel identity $V_h$ determines the set
$\mathcal K_{\mathrm{tumor}}$ of Tx--Rx paths that traverse the tumor-bearing
vessel, whereas $z_h$ determines the remaining post-tumor distance to the
Rx. For the $k$-th path, $k\in\mathcal K_{\mathrm{tumor}}$, this distance is
\begin{align}
d_k(\mathcal L_{\mathrm{tum}})
&=
M_h-z_h
+
\sum_{\substack{
V_j\in\mathcal S_k:\\
V_j\text{ downstream of }V_h
}}
M_j.
\label{eq:k_path_downstream_distance}
\end{align}
Here, $M_h-z_h$ is the remaining distance within the tumor-bearing vessel,
while the summation accounts for all subsequent vessels along path $k$.
Hence, paths traversing the same tumor location may have different
downstream distances, resulting in different post-tumor transport
times and CT states at the Rx.

Existing vascular transport models characterize the stochastic propagation of polymersomes through the network in terms of the elapsed Tx--Rx propagation time $\rho$ \cite{jakumeit2025mixture}. While this temporal description is sufficient for conventional transport analysis, the proposed CT framework additionally requires the internal chemical state carried by each polymersome. Specifically, the Rx must characterize both the arrival time and the corresponding SNARF protonated fraction $\alpha$. 

\subsection{Joint Channel Model for Chemical Timers}
\label{sec:joint_channel_response}
We now jointly characterize the vascular propagation time and the
CT state observed at the Rx. Let
$\rho=t-t_{\mathrm{Tx}}>0$ denote the time since the Tx released the agents impulsively, and 
$\alpha(t)\in[0,1]$ the SNARF protonated fraction upon arrival at the Rx.
For path $k$, let $f_{\rho,\alpha|k}(\rho,\alpha)$ denote the joint
density of $(\rho,\alpha)$ conditioned on propagation along that path.
The overall joint density is then the path-weighted mixture
\begin{align}
f_{\rho,\alpha}(\rho,\alpha)
=
\sum_{k=1}^{K}
\pi_k
f_{\rho,\alpha|k}(\rho,\alpha),
\label{eq:joint_rho_alpha_mixture}
\end{align}
where $\pi_k$ is the probability that a polymersome propagates along path $k$, given in Eq. \eqref{eq:path_probability}.
We will first state the MIGHT model \cite{jakumeit2025mixture} separately for $\rho$ and then derive the above-mentioned joint density based on that.

\subsubsection*{MIGHT representation of vascular transport}
Under advection–diffusion transport in the Aris-Taylor regime, the MIGHT model \cite{jakumeit2025mixture} approximates the first-passage (propagation) time (FPT) along Tx–Rx path \(k\) by a single inverse Gaussian (IG) path response as follows
\begin{align}
h_{k}(\rho)&=
f_{\mathrm{IG}}(\rho;\mu_k,\theta_k) \nonumber \\
&=
\frac{\mu_k}{\sqrt{2\pi\theta_k \rho^3}}
\exp\left(
-\frac{(\rho-\mu_k)^2}{2\theta_k \rho}
\right),
\qquad \rho>0,
\label{eq:might_ig_pdf}
\end{align}
where $\mu_k$ is the mean propagation delay, and $\theta_k$ is the dispersion parameter for path $k$, which is defined as $\theta_k=\frac{\sigma_k^2}{\mu_k}$, with variance $\sigma_k^2$.
Following~\cite{jakumeit2025mixture}, we can write $\mu_k$ and $\sigma_k^2$ respectively as 
\begin{subequations}
    \label{eq:mu_sigma_might}
    \begin{align}
        \mu_k
        &=
        \sum_{j=1}^{J_k} \mu_{i_{k,j}}
        =
        \sum_{j=1}^{J_k}
        \frac{M_{i_{k,j}}}{v_{i_{k,j}}},
        \label{eq:mu_sigma_might_a}
        \\
        \sigma_k^2
        &=
        \sum_{j=1}^{J_k} \sigma_{i_{k,j}}^2
        =
        \sum_{j=1}^{J_k}
        \frac{2D_{i_{k,j}}^{\mathrm{eff}}M_{i_{k,j}}}
             {v_{i_{k,j}}^{3}}.
             \label{eq:mu_sigma_might_b}
    \end{align}
\end{subequations}
where $M_{i_{k,j}}$, $v_{i_{k,j}}$, and
$D_{i_{k,j}}^{\mathrm{eff}}$ denote the length,
average flow velocity, and effective axial dispersion
coefficient of vessel $V_{i_{k,j}}$, respectively.
Furthermore, $\mu_{i_{k,j}}$ and
$\sigma_{i_{k,j}}^2$ denote the mean and variance
of the propagation time through that vessel, respectively.
Following the MIGHT formulation in  \cite{jakumeit2025mixture}, the single-IG path response in Eq.~\eqref{eq:might_ig_pdf}  is a moment-matched approximation to the convolution-based FPT distribution of the individual vessel segments, which preserves the corresponding path mean and variance.
Then, the global network impulse response is represented as a weighted mixture of IG path responses as
\begin{align}
h(\rho)
=&
\sum_{k=1}^{K}
\pi_k h_{k}(\rho) =
\sum_{k=1}^{K}
\pi_k
f_{\mathrm{IG}}(\rho;\mu_k,\theta_k),
\label{eq:k_path_degraded_might_cir}
\end{align}
where $h_{k}(\rho)$ denotes the impulse response of the $k$-th path. 

For a tumor location $\mathcal L_{\mathrm{tum}}$ and the downstream distance from this point to the Rx, $d_k(\mathcal L_{\mathrm{tum}})$,
the total propagation time on a tumor-traversing path $k$ can be decomposed as
\begin{align}
\rho_k=\rho_{\mathrm u,k}+\rho_{\mathrm d,k},
\label{eq:rho_up_down_decomposition}
\end{align}
where, Assumptions \ref{itm:A8} and \ref{itm:A9}, \(\rho_{\mathrm u,k}\) includes both pre-tumor and intra-tumor propagation, while \(\rho_{\mathrm d,k}\) represents the CT recovery time.

Let $M_{\mathrm u,i}$ and $M_{\mathrm d,i}$ denote the upstream
and downstream portions of vessel $V_i$ relative
to the tumor-exit location, respectively, with
zero length assigned to portions outside the
corresponding section. In particular,
$M_{\mathrm u,h}=z_h$ and $M_{\mathrm d,h}=M_h-z_h$.
The MIGHT parameters, for path $k$ and 
$s\in\{\mathrm u,\mathrm d\}$, are
\begin{subequations}
\label{eq:split_might_parameters}
\begin{align}
\mu_{s,k}
&=\sum_{j=1}^{J_k}
\frac{M_{s,i_{k,j}}}{v_{i_{k,j}}},
\\
\sigma_{s,k}^2
&=\sum_{j=1}^{J_k}
\frac{2D_{\mathrm{eff},i_{k,j}}
M_{s,i_{k,j}}}{v_{i_{k,j}}^3},
\\
\theta_{s,k}
&=\frac{\sigma_{s,k}^2}{\mu_{s,k}}.
\end{align}
\end{subequations}
Then, the corresponding path responses can be written as
\begin{subequations}
\label{eq:might_segment_pdfs}
\begin{align}
h_{\mathrm u,k}(u)
&=
f_{\mathrm{IG}}(u;\mu_{\mathrm u,k},\theta_{\mathrm u,k}),
\label{eq:might_upstream_pdf}\\
h_{\mathrm d,k}(\tau)
&=
f_{\mathrm{IG}}(\tau;\mu_{\mathrm d,k},\theta_{\mathrm d,k}).
\label{eq:might_downstream_pdf}
\end{align}
\end{subequations}
Because the upstream propagation time $\rho_{\mathrm u,k}$ and the post-tumor propagation time $\tau_{\mathrm c,k}$ are independent,
\begin{align}
f_{\rho_{\mathrm u,k},\rho_{\mathrm d,k}}(u,\tau\mid k)
=
h_{\mathrm u,k}(u)\,h_{\mathrm d,k}(\tau),
\label{eq:up_down_independent}
\end{align}
where $\mathrm u$ and $\tau$ denote realizations of $\rho_{\mathrm u,k}$ and $\rho_{\mathrm d,k}$, respectively.
Applying the MIGHT construction separately to the upstream
and downstream portions preserves the corresponding first two
propagation-time moments. 
Given Eq. \eqref{eq:rho_up_down_decomposition} and the independence of the two propagation
times, the total propagation-time density obtained
from the split path is 
\begin{align}
(h_{\mathrm u,k}*h_{\mathrm d,k})(\rho)
=
\int_0^\rho
h_{\mathrm u,k}(u)h_{\mathrm d,k}(\rho-u)\,du,
\quad \rho>0,
\end{align}
where $*$ denotes convolution. The density is
zero for $\rho\leq 0$.
Its mean and variance are
\begin{subequations}
\label{eq:mu_sigma_split}
\begin{align}
\mu_k &= \mu_{\mathrm u,k}+\mu_{\mathrm d,k},\\
\sigma_k^2 &= \sigma_{\mathrm u,k}^2+\sigma_{\mathrm d,k}^2.
\end{align}
\end{subequations}
which are the moments used to parameterize the single-IG
MIGHT representation $h_k(\rho)$ of the complete path, since the upstream and downstream lengths sum to the vessel lengths and the transport parameters are constant within each vessel. Hence,
\begin{align}
(h_{\mathrm u,k}*h_{\mathrm d,k})(\rho)
= h_k(\rho).
\label{eq:might_split_consistency}
\end{align}
The approximation arises because the convolution of the two IG
densities can be accurately approximated by a single IG with matching mean and variance \cite{jakumeit2025mixture}.

\subsubsection*{Paths not traversing the tumor}
Polymersomes in paths \(k\notin\mathcal K_{\mathrm{tumor}}\) never encountered the tumor, so their lumen is at physiological equilibrium and the protonation state is 
\begin{align}
\alpha_{\mathrm{base}}
=
\frac{C_{\mathrm{H,N}}}
{C_{\mathrm{H,N}}+10^{-\mathrm{pK}_{\mathrm a,\mathsf{S}}}},
\qquad
C_{\mathrm{H,N}}=10^{-\mathrm{pH}_{\mathrm N}}.
\label{eq:alpha_base_joint}
\end{align}
The propagation time of these polymersomes also follows the MIGHT path response, resulting in
\begin{align}
f_{\rho,\alpha|k}^{\mathrm{base}}(\rho,\alpha)
&=
h_k(\rho)
\delta(\alpha-\alpha_{\mathrm{base}}) \nonumber\\
&=
f_{\mathrm{IG}}(\rho;\mu_k,\theta_k)
\delta(\alpha-\alpha_{\mathrm{base}}),
\label{eq:joint_non_tumor_path}
\end{align}
where \(\delta(\cdot)\) denotes the Dirac delta distribution, which reflects that polymersomes on a non-tumor-traversing path remain deterministically at the baseline protonation state \(\alpha_{\mathrm{base}}\).

\subsubsection*{Paths traversing the tumor}
Consider a path $k\in\mathcal K_{\mathrm{tumor}}$ with
total Tx--Rx propagation time given by
Eq.~\eqref{eq:rho_up_down_decomposition}.
Under Assumptions \ref{itm:A9} and \ref{itm:A10},
the SNARF protonated fraction at the Rx depends
solely on the post-tumor propagation time through
a common recovery function defined as
\begin{align}
\alpha
=
\Gamma(\rho_{\mathrm d,k})
\triangleq
\frac{
C_{\mathrm {H,i}}^{\mathrm{act}}(\rho_{\mathrm d,k})
}{
C_{\mathrm {H,i}}^{\mathrm{act}}(\rho_{\mathrm d,k})
+
10^{-\mathrm{pK}_{\mathrm a,\mathsf{S}}}
},
\label{eq:gamma_timer_mapping}
\end{align}
where $C_{\mathrm{H,i}}^{\mathrm{act}}(\tau)$ denotes the lumen
proton concentration at an elapsed time $\tau$ after tumor exit obtained from Eq. \eqref{eq:unbuffered_chi_dynamics} using the common reference exposure and the saturated tumor-exit initial condition specified below.

Under Assumption~\ref{itm:A9}, the polymersome reaches
the activation-saturated state before tumor exit.
Hence, the post-tumor dynamics are initialized at
$\tau=0$ by
\begin{subequations}
\label{eq:saturated_exit}
\begin{align}
C_{\mathrm{H,i}}^{\mathrm{act}}(0)
&= C_{\mathrm{H,e,T}}=10^{-\mathrm{pH}_\mathrm T},
\label{eq:saturated_exit_CH}
\\
\alpha_{\mathrm{exit}}
&=
\alpha_{\mathrm{eq},T}
\triangleq
\frac{
C_{\mathrm{H,e,T}}
}{
C_{\mathrm{H,e,T}}+10^{-\mathrm{pK}_{\mathrm a,\mathsf{S}}}
}.
\label{eq:saturated_exit_alpha}
\end{align}
\end{subequations}
\noindent
Together with the common post-tumor exposure in
Assumption~\ref{itm:A10}, this yields a deterministic
recovery mapping $\alpha(\rho_{\mathrm d,k})
=\Gamma(\rho_{\mathrm d,k})$, shared by all candidate
tumor-bearing vessels and positions. Since the
post-tumor propagation time $\rho_{\mathrm d,k}$
remains random, the chemical state at the Rx is
deterministic conditional on $\rho_{\mathrm d,k}$,
but stochastic across polymersomes.

For the strictly monotone reference pH recovery and saturated initialization considered here, \(\Gamma(\tau)\) decreases strictly for \(\tau>0\), from \(\alpha_{\mathrm{exit}}\) toward \(\alpha_{\mathrm{base}}\). 
We denote the elapsed post-tumor time by
\begin{align}
\tau_\alpha
\triangleq
\Gamma^{-1}(\alpha),
\qquad
\alpha_{\mathrm{base}}
<
\alpha
<
\alpha_{\mathrm{exit}}.
\label{eq:gamma_inverse}
\end{align}
For the adopted post-tumor pH evolution, the recovery mapping
$\Gamma(\tau)$ generally does not admit a simple closed-form inverse.
Therefore, $\Gamma(\tau)$ is obtained from the post-tumor lumen
dynamics in Section~\ref{sect:activation_model}, and
$\tau_\alpha=\Gamma^{-1}(\alpha)$ is evaluated numerically.

For a given pair $(\rho,\alpha)$, the upstream and downstream
propagation times are consequently
\begin{align}
\rho_{\mathrm d,k}
&=
\tau_\alpha,
&
\rho_{\mathrm u,k}
&=
\rho-\tau_\alpha.
\label{eq:rho_alpha_mapping}
\end{align}
We now transform the independent variables
$(\rho_{\mathrm u,k},\rho_{\mathrm d,k})$ to $(\rho,\alpha)$. The Jacobian of the
inverse transformation is
\begin{align}
\mathbf J(\rho,\alpha)
&=
\frac{
\partial(\rho_{\mathrm u,k},\rho_{\mathrm d,k})
}{
\partial(\rho,\alpha)
}
\nonumber\\
&=
\begin{bmatrix}
1 & -\dfrac{\mathrm d\tau_\alpha}{\mathrm d\alpha}
\\[2mm]
0 & \dfrac{\mathrm d\tau_\alpha}{\mathrm d\alpha}
\end{bmatrix},
\label{eq:rho_alpha_jacobian}
\end{align}
and 
\begin{align}
\left|
\det\mathbf J(\rho,\alpha)
\right|
=
\left|
\frac{\mathrm d\tau_\alpha}{\mathrm d\alpha}
\right|.
\label{eq:rho_alpha_jacobian_det}
\end{align}

Since $\tau_\alpha=\Gamma^{-1}(\alpha)$, where
$\Gamma'(\tau_\alpha)
\triangleq
\left.\frac{\mathrm d\Gamma(\tau)}{\mathrm d\tau}
\right|_{\tau=\tau_\alpha}$,
the inverse-function theorem \cite{rudin2021principles} gives
\begin{align}
\left|
\frac{\mathrm d\tau_\alpha}{\mathrm d\alpha}
\right|
=
\frac{1}{
\left|
\Gamma'(\tau_\alpha)
\right|
}.
\label{eq:inverse_gamma_derivative}
\end{align}

Since $\rho_{\mathrm u,k}$ and $\rho_{\mathrm d,k}$ are independent, their
joint density conditioned on path $k$ is given by
Eq.~\eqref{eq:up_down_independent}. Applying the change-of-variables theorem then
gives the joint density of the propagation time and
CT state for a tumor-traversing path as
\begin{align}
f_{\rho,\alpha|k}^{\mathrm{act}}(\rho,\alpha)
&=
h_{\mathrm u,k}(\rho-\tau_\alpha)
h_{\mathrm d,k}(\tau_\alpha)
\left|
\frac{d\tau_\alpha}{d\alpha}
\right|
\nonumber\\
&\quad\times
\mathbbm{1}_{\{0<\tau_\alpha<\rho\}}
\mathbbm{1}_{\{\alpha_{\mathrm{base}}<\alpha<\alpha_{\mathrm{exit}}\}} .
\end{align}
Here, $\tau_\alpha=\Gamma^{-1}(\alpha)$, and by
Eq.~\eqref{eq:inverse_gamma_derivative},
$\left|d\tau_\alpha/d\alpha\right|
=1/|\Gamma'(\tau_\alpha)|$.
The first indicator ensures
physically admissible positive upstream and downstream propagation
times, while the second restricts the chemical state to the
post-tumor recovery range.

\subsubsection*{Joint density model}

Having derived the path-conditional joint densities for
non-tumor and tumor-traversing paths, the complete
path-conditional density of the propagation time $\rho$
and SNARF protonated fraction $\alpha$ can be written as
\begin{align}
f_{\rho,\alpha|k}(\rho,\alpha)
&=
I_{\mathrm{enc},k}
f_{\rho,\alpha|k}^{\mathrm{act}}(\rho,\alpha)
\nonumber\\
&\quad+
\left(1-I_{\mathrm{enc},k}\right)
f_{\rho,\alpha|k}^{\mathrm{base}}(\rho,\alpha),
\label{eq:joint_path_conditional}
\end{align}
where $I_{\mathrm{enc},k}=1$ if path $k$ traverses the
tumor-bearing vessel and $I_{\mathrm{enc},k}=0$ otherwise.

Finally, averaging over all $K$ Tx--Rx paths according to
their path probabilities $\pi_k$, the network-wide joint
density, given in Eq. \eqref{eq:joint_rho_alpha_mixture} becomes
\begin{align}
f_{\rho,\alpha}(\rho,\alpha)
&=
\sum_{k=1}^{K}
\pi_k
\Big[
I_{\mathrm{enc},k}
f_{\rho,\alpha|k}^{\mathrm{act}}(\rho,\alpha)
\nonumber\\
&\hspace{14mm}
+
\left(1-I_{\mathrm{enc},k}\right)
f_{\rho,\alpha|k}^{\mathrm{base}}(\rho,\alpha)
\Big].
\label{eq:joint_network_density}
\end{align}
This formulation jointly accounts for the vascular path taken
by a polymersome and its corresponding CT state.
For tumor-traversing paths, the state $\alpha$ depends on the
post-tumor propagation time through the recovery mapping
$\Gamma(\rho_{d,k})$, whereas polymersomes propagating along
non-tumor paths remain at the physiological baseline
$\alpha_{\mathrm{base}}$. The single-path case follows directly
by setting $K=1$ and $\pi_1=1$.

Marginalizing the joint density over the CT state gives the propagation-time density
\begin{align}
f_\rho(\rho)
&=
\int_0^1 f_{\rho,\alpha}(\rho,\alpha)\,\mathrm{d}\alpha
\approx
\sum_{k=1}^{K}\pi_k h_k(\rho)
=
h(\rho).
\label{eq:marginalized_rho_density}
\end{align}

Thus, under Assumption~\ref{itm:A8}, tumor exposure modifies the chemical state without altering the underlying hemodynamic transport, such that marginalizing over the chemical state recovers the conventional MIGHT propagation-time distribution, up to the MIGHT approximation. Having established the network-wide joint density \(f_{\rho,\alpha}(\rho,\alpha)\) of propagation time and SNARF protonated fraction at the Rx, we next average this density over each receiver observation window to obtain the mean fluorescence readout
\section{Readout Model}
\label{sect:readout_model}

In this section, we formulate an optical readout in which the Rx excites the SNARF-loaded polymersomes at \(\lambda_{\mathrm{ex}}=488\,\mathrm{nm}\) and measures their emission at \(\lambda_0=580\,\mathrm{nm}\). 
Carboxy-SNARF-5F exhibits pH-dependent emission bands near \(580\,\mathrm{nm}\) and \(640\,\mathrm{nm}\), associated predominantly with the protonated and deprotonated forms, respectively \cite{thermofisher_snarf_2003}. 
We select the \(580\,\mathrm{nm}\) band because tumor-induced acidification increases the protonated fraction and hence the measured fluorescence, which subsequently decays toward baseline during post-tumor recovery. 
The resulting scalar signal therefore directly encodes the CT state. 

At sampling time $t_l$, the Rx observes the aggregate fluorescence emitted by all polymersomes arriving at the Rx within the readout window, $\mathcal{W}_l$, where
\begin{align}
    \mathcal{W}_l
    =
    [t_l,t_l+\Delta t).
\end{align}
Here, $l \in \{1,\ldots,L\}$ is the index of the readout window and $L$ denotes the total number of readout windows.
The activated polymersomes in each window may have different post-tumor recovery times, $\tau$, and consequently different lumen pH values, $\mathrm{pH}_\mathrm i$, and SNARF protonated fractions, $\alpha$. Thus, the scalar fluorescence contribution of each polymersome is first modeled individually, and the deterministic readout model is then obtained by averaging over the polymersome population in the receiver window.

\begin{figure}
    \centering
    \includegraphics[width=0.99\linewidth]{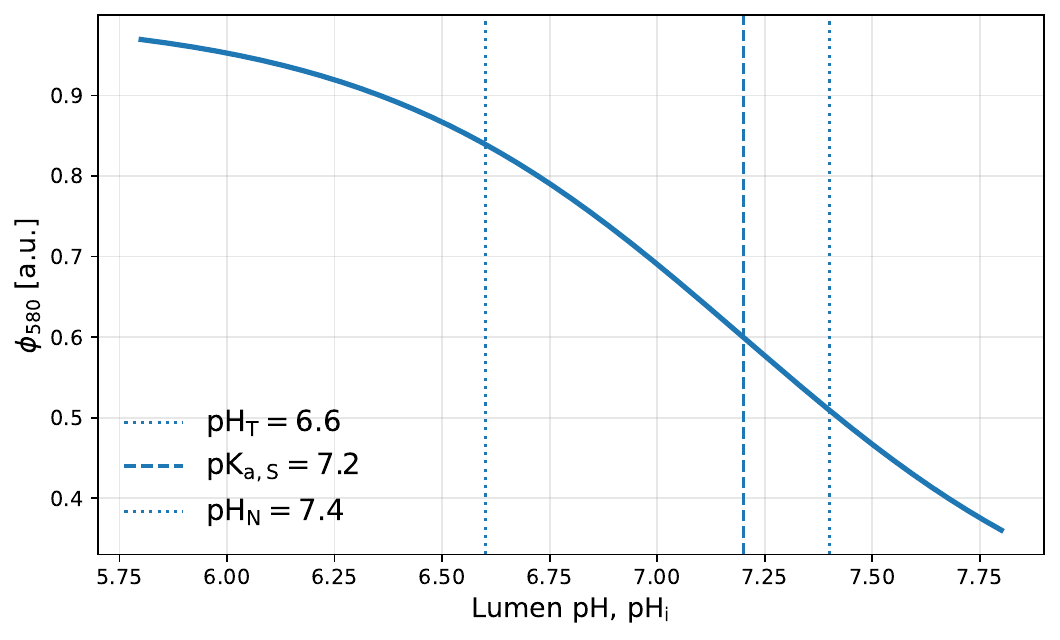}
    \caption{Per-polymersome fluorescence \(\phi_{580}\), Eq. \eqref{eq:single_poly_scalar_fluorescence}, as a function of the lumen \(\mathrm{pH}_\mathrm i\). The vertical markers indicate \(\mathrm{pH}_\mathrm T=6.6\), the SNARF apparent \(\mathrm{pK}_{\mathrm a,\mathsf{S}}=7.2\), and the physiological pH \(\mathrm{pH}_\mathrm N=7.4\). Since the $580\, \mathrm{nm}$ channel is dominated by the protonated SNARF form, \(\phi_{580}\) increases as the lumen becomes more acidic.}
    \label{fig:f580_vs_lumen_pH}
\end{figure}

For a single polymersome \(\gamma\), the SNARF population is modeled as a two-state mixture of protonated and deprotonated molecules, with fractions
\(\alpha_\gamma\) and \(1-\alpha_\gamma\), respectively. See Section \ref{sect:activation_model} for details.  
The emission spectra of the protonated and
deprotonated forms of carboxy-SNARF-5F overlap,
such that both forms contribute to the detected
fluorescence at the selected wavelength $\lambda_0$ \cite{thermofisher_snarf_2003}. 
Under fixed excitation, constant dye loading, and a linear detector response, fluorescence contributions from the two molecular populations are additive \cite{gauthier2020intra}, and can be modeled for  polymersome \(\gamma\) as 
\begin{align}
    \phi_{\lambda_0}(\alpha_\gamma)
    &\triangleq
    \alpha_\gamma s_\mathrm H^0
    +(1-\alpha_\gamma)s_\mathrm D^0
    \nonumber\\
    &=
    s_\mathrm D^0+\alpha_\gamma\left(s_\mathrm H^0-s_\mathrm D^0\right),
    \label{eq:single_poly_scalar_fluorescence}
\end{align}
where \(s_\mathrm H^0\) and \(s_\mathrm D^0\) denote the normalized fluorescence contributions of the limiting chromophore-protonated and chromophore-deprotonated forms of carboxy-SNARF-5F, respectively, at \(\lambda_0\). 
These quantities can be obtained experimentally by recording the emission of SNARF-loaded polymersomes in strongly acidic and basic calibration buffers using the same excitation wavelength, optical filters, detector gain, and acquisition settings as the receiver. 
Fig. \ref{fig:f580_vs_lumen_pH} shows the fluorescence response at \(\lambda_0=580\,\mathrm{nm}\) over a range oh $\mathrm{pH}_\mathrm i$, calculated using Eq. \eqref{eq:single_poly_scalar_fluorescence}. 
The parameter values used for Fig. \ref{fig:f580_vs_lumen_pH} are given in Table \ref{tab:single_path_parameter_values}.
At this wavelength, the protonated SNARF form contributes more strongly than the deprotonated form; therefore the per-polymersome fluorescence \(\phi_{580}\) is higher at acidic lumen pH values and lower near the physiological baseline. 
This establishes the $580\, \mathrm{nm}$ readout as a direct indicator of tumor-induced acidification and subsequent chemical recovery and will be used for our numerical evaluations in Section \ref{sect:evaluations}. 
Consistent with the flow-through receiver model introduced in Section \ref{sec:system_model}, we represent the observation in each readout window by the fluorescence contributions of polymersomes arriving during that window.

\subsection{Readout Observation}
\label{subsec:stochastic_readout_observation}

We first formulate the readout at the stochastic population level. 
Let $\mathcal{A}_l$ denote the random set of polymersomes arriving in the readout window $\mathcal{W}_l$. 
The fluorescence, $Y_{\mathrm{Rx}}(t_l) \in \mathbb{R}$, observed by the Rx at sampling time
$t_l$ is
\begin{align}
    Y_{\mathrm{Rx}}(t_l)
    =
    \sum_{j\in\mathcal{A}_l}
    \phi_{\lambda_0}\!\left(\alpha_{j,l}\right)
    +
    \Omega_{l} ,
    \label{eq:stochastic_scalar_readout}
\end{align}
where $\Omega_l$ denotes the additive receiver noise in the $l$-th
readout window.
Note that Eq.~\eqref{eq:stochastic_scalar_readout} is a stochastic observation model because the polymersome arrivals, their propagation times, and their CT states at the Rx, are random, in addition to the receiver noise $\Omega_l$.

\subsection{Statistical Readout Model}
\label{subsec:statistical_readout}

We next characterize the statistical properties of the stochastic
receiver observation in Eq.~\eqref{eq:stochastic_scalar_readout}.
Let
\begin{align}
\mathcal R_l
=
[t_l-t_{\mathrm{Tx}},\,t_l+\Delta t-t_{\mathrm{Tx}})
\label{eq:rx_prop_window}
\end{align}
denote the propagation-time interval corresponding to the receiver observation window $\mathcal W_l$. 

To expose the different sources of randomness in the receiver
signal, define 
\begin{align}
I_{x,l}
\triangleq
\mathbbm{1}\{\rho_x\in\mathcal R_l\},
\end{align}
which indicates whether the $x$-th transmitted polymersome is observed in window $\mathcal W_l$. The aggregate fluorescence from Eq. \eqref{eq:stochastic_scalar_readout} can then be written equivalently as
\begin{align}
Y_{\mathrm{Rx}}(t_l)
&=
\sum_{x=1}^{N_{\mathrm{Tx}}}
I_{x,l}\,
\phi_{\lambda_0}(\alpha_x) +\Omega_l.
\label{eq:population_readout}
\end{align}
We assume that the receiver-noise samples are independent of the polymersome propagation process and satisfy $\Omega_l\sim\mathcal N(0,\sigma_\Omega^2)$, where $\sigma_\Omega^2$ denotes the receiver-noise variance, assumed constant across all observation windows \cite{liu2012novel}.
For $L$ sampling times, the complete observation vector is 
\begin{align}
    \mathbf{y} = [Y_{\mathrm{Rx}}(t_1), Y_{\mathrm{Rx}}(t_2), \ldots, Y_{\mathrm{Rx}}(t_L)] \in \mathbb{R}^{L}.
    \label{eq:complete_obs_vector_y}
\end{align}

Using the joint
density $f_{\rho,\alpha}(\rho,\alpha)$ and its marginal
$f_\rho(\rho)$, the probability that a transmitted polymersome
is observed in window $\mathcal W_l$ is
\begin{align}
G_l
&=
\Pr\{\rho\in\mathcal R_l\}
\nonumber\\
&=
\int_{\mathcal R_l}\int_0^1
f_{\rho,\alpha}(\rho,\alpha)
\,\mathrm d\alpha\,\mathrm d\rho
=
\int_{\mathcal R_l} f_\rho(\rho)\,\mathrm d\rho .
\label{eq:window_probability}
\end{align}
Hence, for $N_{\mathrm{Tx}}$ independently propagating
polymersomes, the expected number of polymersomes observed
in $\mathcal W_l$ is $N_{\mathrm{Tx}}G_l$.

For a candidate tumor location $\mathcal L_{\mathrm{tum}}$, the
conditional mean SNARF protonated fraction of a polymersome
observed in $\mathcal W_l$ is
\begin{align}
\bar{\alpha}_l(\mathcal L_{\mathrm{tum}})
&\triangleq
\mathbb E[
\alpha
\mid
\rho\in\mathcal R_l;\mathcal L_{\mathrm{tum}}
]
\nonumber\\
&=
\frac{1}{G_l}
\int_{\mathcal R_l}\int_0^1
\alpha\,
f_{\rho,\alpha}
(\rho,\alpha;\mathcal L_{\mathrm{tum}})
\,\mathrm d\alpha\,\mathrm d\rho ,
\label{eq:average_window_alpha}
\end{align}
where $G_l>0$. Thus, $G_l$ determines how many polymersomes are expected to be observed
within the receiver window, whereas $\bar{\alpha}_l$ characterizes their average CT state.
We define the conditional mean
per-polymersome fluorescence as
\begin{align}
m_{\phi,l}(\mathcal L_{\mathrm{tum}})
&\triangleq
\mathbb E[
\phi_{\lambda_0}(\alpha)
\mid
\rho\in\mathcal R_l;
\mathcal L_{\mathrm{tum}}
]
\nonumber\\
&=
s_D^0+
\bar{\alpha}_l(\mathcal L_{\mathrm{tum}})
\left(s_H^0-s_D^0\right),
\label{eq:window_phi_mean}
\end{align}

We further define the conditional second moment of the SNARF
protonated fraction as
\begin{align}
\overline{\alpha_l^2}(\mathcal L_{\mathrm{tum}})
&\triangleq
\mathbb E\!\left[
\alpha^2
\mid
\rho\in\mathcal R_l;
\mathcal L_{\mathrm{tum}}
\right]
\nonumber\\
&=
\frac{1}{G_l}
\int_{\mathcal R_l}\int_0^1
\alpha^2
f_{\rho,\alpha}
(\rho,\alpha;\mathcal L_{\mathrm{tum}})
\,\mathrm d\alpha\,\mathrm d\rho .
\label{eq:window_second_moment_alpha}
\end{align}
Since the per-polymersome fluorescence in Eq.~\eqref{eq:single_poly_scalar_fluorescence}
is affine in $\alpha$, its conditional variance is
\begin{align}
\sigma_{\phi,l}^2(\mathcal L_{\mathrm{tum}})
&\triangleq
\operatorname{Var}\!\left[
\phi_{\lambda_0}(\alpha)
\mid
\rho\in\mathcal R_l;
\mathcal L_{\mathrm{tum}}
\right]
\nonumber\\
&=
\left(s_H^0-s_D^0\right)^2
\left[
\overline{\alpha_l^2}(\mathcal L_{\mathrm{tum}})
-
\bar{\alpha}_l^2(\mathcal L_{\mathrm{tum}})
\right].
\label{eq:window_phi_variance}
\end{align}

\begin{theorem}[Gaussian population-level readout]
\label{thm:gaussian_population_readout}
Consider $L$ non-overlapping observation windows and
independently propagating polymersomes. If the expected
number of polymersomes in each relevant observation window
is sufficiently large, i.e.,
\begin{align}
N_{\mathrm{Tx}}G_l \gg 1 ,
\label{eq:large_population_condition}
\end{align}
then, by the multivariate central limit theorem \cite{kwak2017central}, the receiver observation vector $\mathbf y$ 
is approximately jointly Gaussian, conditioned on
$\mathcal L_{\mathrm{tum}}$,
\begin{align}
\mathbf y
\mid\mathcal L_{\mathrm{tum}}
\;\dot{\sim}\;
\mathcal N
\left(
\mathbf m(\mathcal L_{\mathrm{tum}}),
\boldsymbol{\Sigma}(\mathcal L_{\mathrm{tum}})
\right).
\label{eq:full_joint_gaussian_readout}
\end{align}
The mean vector is given by
\begin{align}
[\mathbf m(\mathcal L_{\mathrm{tum}})]_l
&=
N_{\mathrm{Tx}}G_l
m_{\phi,l}(\mathcal L_{\mathrm{tum}}),
\label{eq:full_readout_mean}
\end{align}
and the covariance matrix has entries
\begin{align}
&[\boldsymbol{\Sigma}(\mathcal L_{\mathrm{tum}})]_{l,l'}
\nonumber\\
&=
\begin{cases}
N_{\mathrm{Tx}}G_l
\sigma_{\phi,l}^2
+
N_{\mathrm{Tx}}G_l(1-G_l)
m_{\phi,l}^2
+
\sigma_\Omega^2,
& l=l',
\\[1mm]
-
N_{\mathrm{Tx}}G_lG_{l'}
m_{\phi,l}m_{\phi,l'},
& l\neq l',
\end{cases}
\label{eq:full_readout_covariance}
\end{align}
where the dependence of $m_{\phi,l}$ and
$\sigma_{\phi,l}^2$ on $\mathcal L_{\mathrm{tum}}$ has been
omitted in Eq.~\eqref{eq:full_readout_covariance} for compactness.
\end{theorem}

\begin{proof}
Let $X_{i,l}=I_{i,l}\phi_{\lambda_0}(\alpha_i)$ denote
the contribution of polymersome $i$ to observation window $l$.
From Eqs.~\eqref{eq:window_probability}--\eqref{eq:window_phi_variance},
\begin{align}
\mathbb{E}[X_{i,l}]
&=G_l m_{\phi,l},\\
\mathbb{E}[X_{i,l}^2]
&=G_l(\sigma_{\phi,l}^2+m_{\phi,l}^2).
\end{align}
Since the observation windows do not overlap,
$X_{i,l}X_{i,l'}=0$ for $l\neq l'$.
Therefore,
\begin{align}
\operatorname{Var}(X_{i,l})
&=G_l\sigma_{\phi,l}^2
+G_l(1-G_l)m_{\phi,l}^2,\\
\operatorname{Cov}(X_{i,l},X_{i,l'})
&=-G_lG_{l'}m_{\phi,l}m_{\phi,l'},
\quad l\neq l'.
\end{align}
Summing over $N_{\mathrm{Tx}}$ independent polymersomes
and adding the independent receiver noise yields
Eqs.~\eqref{eq:full_readout_mean} and \eqref{eq:full_readout_covariance}.
Finally, for $N_{\mathrm{Tx}}G_l\gg 1$, the multivariate
central limit theorem implies the Gaussian approximation
in Eq.~\eqref{eq:full_joint_gaussian_readout}.
\end{proof}

The individual terms in
Eq.~\eqref{eq:full_readout_covariance} have distinct physical
origins. The term
$N_{\mathrm{Tx}}G_l(1-G_l)m_{\phi,l}^2$ is caused by the
random number of polymersomes arriving in the observation window
$\mathcal W_l$, whereas
$N_{\mathrm{Tx}}G_l\sigma_{\phi,l}^2$ accounts for variations
in the CT states, and hence in the fluorescence 
of polymersomes arriving within the same window. The negative
off-diagonal covariance results from the fact that a given
polymersome is observed in only one of the non-overlapping
receiver windows. Thus, random transport induces statistical
dependence between observations at different sampling times
even when the receiver-noise samples themselves are
independent.

When receiver noise dominates the population-induced
fluctuations arising from stochastic polymersome
propagation and chemical states, the statistical
readout model can be further simplified, as established
in the following corollary.

\begin{corollary}[Receiver-noise-limited readout]
\label{cor:receiver_limited_readout}
If the population-induced fluctuations in
Eq.~\eqref{eq:full_readout_covariance} are small compared to
the receiver-noise variance, the covariance matrix can be
approximated as
\begin{align}
\boldsymbol{\Sigma}
\approx
\sigma_\Omega^2\mathbf I_L .
\end{align}
The receiver observation model then reduces to
\begin{align}
\mathbf y
\mid\mathcal L_{\mathrm{tum}}
\sim
\mathcal N
\left(
\mathbf m(\mathcal L_{\mathrm{tum}}),
\sigma_\Omega^2\mathbf I_L
\right),
\label{eq:receiver_limited_gaussian}
\end{align}
with the mean vector $\mathbf m(\mathcal L_{\mathrm{tum}})$
unchanged from Theorem~\ref{thm:gaussian_population_readout}.
\end{corollary}

The receiver-noise-limited model given in 
Corollary~\ref{cor:receiver_limited_readout} is employed in the
numerical evaluation section. It retains the location-dependent
mean fluorescence signature while neglecting the residual
population-induced fluctuations and temporal correlations.
The same fixed $\sigma_\Omega$ is used for all observation
windows and tumor-location hypotheses, such that the assumed
receiver noise is signal- and source-independent.

The above statistical model applies to both the single- and
multi-path vascular networks. In the multi-path case, the joint
density $f_{\rho,\alpha}(\rho,\alpha;\mathcal L_{\mathrm{tum}})$, in
Eq.~\eqref{eq:joint_rho_alpha_mixture},
already contains the path probabilities and the 
activated or baseline CT states. Therefore,
$G_l$, $\mu_{\phi,l}$, and $\sigma_{\phi,l}^2$ automatically
account for the contributions of all Tx--Rx paths. 

\begin{figure}
    \centering
    \includegraphics[width=0.99\linewidth]{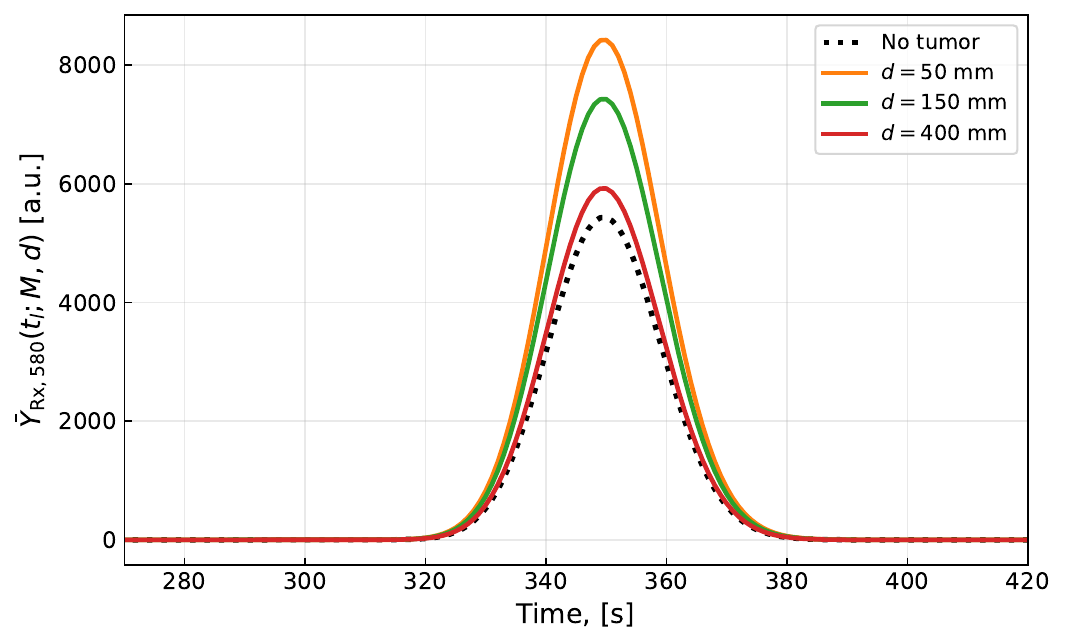}
\caption{
Aggregate, noiseless receiver fluorescence readout
\(\bar Y_{\mathrm{Rx}}^{(1)}(t_l;M,d)\) for a fixed total Tx--Rx path
length \(M=700\,\mathrm{mm}\) and downstream tumor-to-Rx distances
\(d\in\{50,150,400\}\,\mathrm{mm}\), together with the 
no-tumor baseline. 
For fixed $M$, the tumor-bearing signals peak at approximately the same sampling time.
Increasing \(d\) provides more time for post-tumor recovery
before reception and reduces the \(580\,\mathrm{nm}\)
fluorescence amplitude. 
}
    \label{fig:rx_f580_M_d_global_time}
\end{figure}

\subsection{Example Readout Signal for the Single-Path Case}
To illustrate how the tumor location influences the
received fluorescence signature, we first analyze the single-path case in
Fig.~\ref{fig:rx_f580_M_d_global_time}, using parameter values from Table \ref{tab:single_path_parameter_values}. The total Tx--Rx path length is
fixed at \(M=700\,\mathrm{mm}\), while the downstream tumor-to-Rx distance
is varied as \(d\in\{50,150,400\}\,\mathrm{mm}\). Since \(M\) is fixed, the
overall Tx--Rx propagation-time distribution remains approximately
unchanged, and the tumor-bearing signals peak at
nearly the same sampling time. Nevertheless, the different tumor
locations produce distinct receiver signatures. In particular, increasing
\(d\) increases the time available for post-tumor recovery of the
polymersomes before they reach the Rx. As a result, the protonated SNARF
fraction decreases toward its physiological value and the fluorescence at
\(580\,\mathrm{nm}\) is reduced.

Hence, even in a single-path setting, the chemical timer provides
intra-path localization information: tumor locations with different
downstream distances \(d\) give rise to different fluorescence amplitudes
despite having nearly identical arrival-time signatures. For sufficiently
large \(d\), however, the timer has largely recovered before reception. As
illustrated for \(d=400\,\mathrm{mm}\), the received signal then approaches
the no-tumor baseline, reducing the contrast available for tumor detection
and localization. This behavior motivates the receiver-placement analysis
presented later in Section~\ref{sect:evaluations}-A.

\begin{figure}
    \centering
    \includegraphics[width=0.99\linewidth]{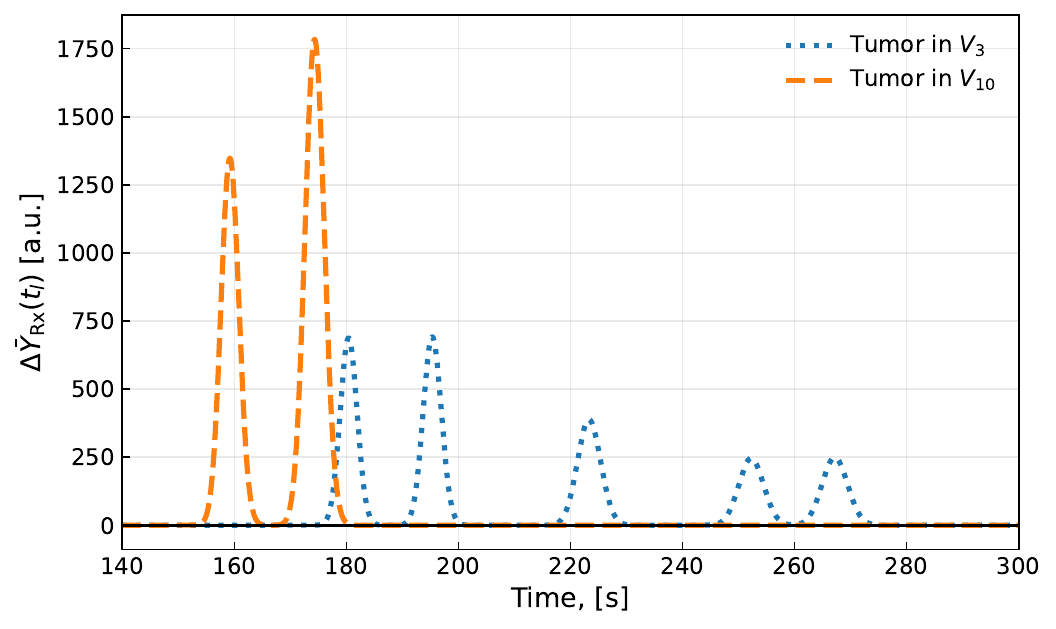}
\caption{
Tumor-induced noiseless receiver fluorescence
$\Delta\bar Y_{\mathrm{Rx}}(t_l)$ for tumors located at 
$\frac{z_h}{M_h}=0.5$ in vessels $V_3$ and $V_{10}$ in the multi-path
vascular network. The different sets of tumor-traversing
Tx--Rx paths produce distinct peak times and amplitudes,
resulting in vessel-dependent temporal fluorescence signatures.
}
    \label{fig:difference_only_baseline}
\end{figure}

\subsection{Example Readout Signal for the $K$-Path Case}
We next consider the multi-path vascular network shown in
Fig.~\ref{fig:k_path_network_schematic}, with parameters given in
Table~\ref{tab:k_path_parameters}. Since each vessel is traversed by a subset of Tx--Rx paths, the tumor location produces a distinct
combination of path-dependent propagation delays. Therefore, we define the
baseline-subtracted fluorescence as
\begin{align}
\Delta\bar Y_{\mathrm{Rx}}(t_l)
=
\bar Y_{\mathrm{Rx}}(t_l)
-
\bar Y_{\mathrm{Rx}}^{\mathrm{no\,tumor}}(t_l).
\label{eq:delta_Y}
\end{align}
where $\bar Y_{\mathrm{Rx}}(t_l)
\triangleq [\mathbf m(\mathcal L_{\mathrm{tum}})]_l$
denotes the mean fluorescence readout for the considered
tumor location, and
$\bar Y_{\mathrm{Rx}}^{\mathrm{no\,tumor}}(t_l)$
denotes the corresponding no-tumor response, which assumes $\alpha=\alpha_{\mathrm{base}}$ for all
polymersomes and is given by
\begin{align}
\bar Y_{\mathrm{Rx}}^{\mathrm{no\,tumor}}(t_l)
=
N_{\mathrm{Tx}}G_l
\left[s_D^0+\alpha_{\mathrm{base}}(s_H^0-s_D^0)\right],
\end{align}
where $G_l$ is given by Eq. \eqref{eq:window_probability}.
Fig.~\ref{fig:difference_only_baseline} shows the resulting tumor-induced
signatures for $z_h/M_h=0.5$ in vessels $V_3$ and $V_{10}$.
The two tumor locations produce clearly different temporal signatures.
A tumor in $V_3$ affects several Tx--Rx paths with different propagation
delays, which results in multiple separated peaks at the Rx. In contrast, a
tumor in $V_{10}$ affects a different subset of paths and 
produces a distinct temporal response. These results illustrate how the
vascular-network topology maps the tumor-bearing vessel to a fluorescence-time signature that can subsequently be
exploited for localization, discussed next.
\section{Tumor Localization using Chemical Timers}
\label{sect:localization}

Our proposed localization framework infers the tumor location
$\mathcal L_{\mathrm{tum}}$ from the fluorescence observation vector
$\mathbf y$ collected at the Rx, using a maximum-likelihood (ML) approach. The corresponding forward model can be written as:
\begin{equation}
\mathcal L_{\mathrm{tum}}
\rightarrow
f_{\rho,\alpha}
\left(\rho,\alpha;\mathcal L_{\mathrm{tum}}\right)
\rightarrow
\left(
\boldsymbol{\mu}(\mathcal L_{\mathrm{tum}}),
\boldsymbol{\Sigma}(\mathcal L_{\mathrm{tum}})
\right)
\rightarrow
\mathbf y.
\label{eq:forward_localization_chain}
\end{equation}

We consider a vascular network with $K$ Tx--Rx paths and $E$
candidate tumor-bearing vessels, with the single-vessel case
obtained by setting $K=E=1$.
As defined in Section~\ref{sect:network_model},
a candidate tumor location is
$\mathcal L_{\mathrm{tum}}=(V_h,z_h)\in\mathcal S$, where
$\mathcal S=\{(V_h,z_h):V_h\in\mathcal V,\,
z_h\in[M_{\mathrm{tum},h},M_h]\}$.
The vessel $V_h$ determines the tumor-traversing paths
through Eqs.~\eqref{eq:k_tumor}--\eqref{eq:k_tumor_I_enc},
while $z_h$ determines their downstream distances
through Eq.~\eqref{eq:k_path_downstream_distance}.
These parameters specify the joint density
$f_{\rho,\alpha}(\rho,\alpha;\mathcal L_{\mathrm{tum}})$
in Eq.~\eqref{eq:joint_network_density}and account for both
tumor-exposed and baseline polymersomes.
The arrival probabilities and the first two conditional moments
of the SNARF protonated fraction obtained from this density
determine the mean vector $\mathbf{m}(\mathcal L_{\mathrm{tum}})$
and covariance matrix $\boldsymbol{\Sigma}(\mathcal L_{\mathrm{tum}})$,
as established in Theorem~\ref{thm:gaussian_population_readout}.
Hence, each candidate tumor location
$\mathcal L_{\mathrm{tum}}\in\mathcal S$ defines a statistical model of the receiver observations,
characterized by $\mathbf m(\mathcal L_{\mathrm{tum}})$
and $\boldsymbol{\Sigma}(\mathcal L_{\mathrm{tum}})$.
Tumor localization can be formulated as determining
the candidate location whose predicted observation distribution
best explains the measured fluorescence vector $\mathbf y$.

\subsection{Maximum-Likelihood Localization}
We estimate the tumor location using ML estimation by selecting the candidate location
that maximizes the likelihood of the observed
fluorescence vector \cite{kay1993statistical}.

Conditioned on a candidate tumor location $\mathcal L_{\mathrm{tum}}$,
the observation vector
$\mathbf y=[y_1,\ldots,y_L]^{\mathsf T}$ is Gaussian with mean
$\mathbf m(\mathcal L_{\mathrm{tum}})$ and covariance matrix
$\boldsymbol{\Sigma}(\mathcal L_{\mathrm{tum}})$. Its conditional probability density, 
$p_{\mathbf y|\mathcal L_{\mathrm{tum}}}
(\mathbf y\mid\mathcal L_{\mathrm{tum}})$,
is given by
\begin{align}
&p_{\mathbf y|\mathcal L_{\mathrm{tum}}}
\left(
\mathbf y\mid\mathcal L_{\mathrm{tum}}
\right)
=
\frac{1}{
(2\pi)^{L/2}
\det(\boldsymbol{\Sigma}(\mathcal L_{\mathrm{tum}}))^{1/2} 
} \cdot \nonumber\\
&\quad \exp\!\left[
-\frac{1}{2}
\left(
\mathbf y-\mathbf m(\mathcal L_{\mathrm{tum}})
\right)^{\mathsf T}
\boldsymbol{\Sigma}(\mathcal L_{\mathrm{tum}})^{-1}
\left(
\mathbf y-\mathbf m(\mathcal L_{\mathrm{tum}})
\right)
\right].
\label{eq:joint_likelihood_location}
\end{align}
The ML estimate of the tumor location is given by
\begin{align}
\widehat{\mathcal L}_{\mathrm{tum,ML}}
&=
\underset{\mathcal L_{\mathrm{tum}}\in\mathcal S}
{\operatorname{arg\,max}}\;
p_{\mathbf y|\mathcal L_{\mathrm{tum}}}
\left(
\mathbf y\mid\mathcal L_{\mathrm{tum}}
\right).
\label{eq:ml_location_general}
\end{align}

When the noise variances are known and independent of
$\mathcal L_{\mathrm{tum}}$, maximizing the likelihood is equivalent to
minimizing the variance-weighted squared difference between the measured
and predicted fluorescence traces \cite{kay1993statistical}, yielding
\begin{align}
\widehat{\mathcal L}_{\mathrm{tum,ML}}
&=
\underset{\mathcal L_{\mathrm{tum}}\in\mathcal S}
{\operatorname{arg\,min}}\;
\left\|
\mathbf\Sigma^{-1/2}
\left[
\mathbf y-
\mathbf m(\mathcal L_{\mathrm{tum}})
\right]
\right\|_2^2,
\label{eq:ml_weighted_least_squares}
\end{align}
where
$\mathbf\Sigma=\operatorname{diag}
(\sigma_1^2,\ldots,\sigma_L^2)$.
For constant noise variance, $\sigma_l^2=\sigma^2$ for all $l$, the common
factor $1/\sigma^2$ does not affect the minimizing candidate, and
Eq.~\eqref{eq:ml_weighted_least_squares} reduces to ordinary least squares
\cite{kay1993statistical}.

\subsubsection*{Single-path special case}
For a single path consisting of one vessel $V_1$ of length $M$, we have
$K=1$, $\pi_1=1$, and $I_{\mathrm{enc},1}=1$. Since the vessel identity
is known, the unknown tumor location can be represented solely by the
downstream tumor-to-Rx distance
\begin{align}
d=M-z_1.
\label{eq:single_path_candidate_distance}
\end{align}
Hence,
$\mathcal L_{\mathrm{tum}}\equiv d\in\mathcal D$. 
Under the receiver-noise-limited model in Corollary~\ref{cor:receiver_limited_readout},
$\mathbf\Sigma=\sigma_\Omega^2\mathbf I$ is independent of the
candidate distance $d$. With the common factor
$1/\sigma_\Omega^2$, the general ML estimator in
Eq.~\eqref{eq:ml_weighted_least_squares} reduces to
\begin{align}
\widehat d_{\mathrm{ML}}
&=
\underset{d\in\mathcal D}
{\operatorname{arg\,min}}\;
\left\|
\mathbf y-\mathbf m(d)
\right\|_2^2.
\label{eq:single_path_ml}
\end{align}
For a continuous candidate interval
$\mathcal D=[d_{\min},d_{\max}]$,
Eq.~\eqref{eq:single_path_ml} defines a one-dimensional bounded
optimization problem that selects the distance whose predicted
fluorescence-time trace best matches the complete measured
receiver sequence. In the numerical evaluations, we
approximate this optimization using a uniformly spaced
distance grid \cite{kay1993statistical}.

For larger vascular networks, the same ML estimator is evaluated over the
candidate set $\mathcal S$ of feasible vessel--position pairs. A direct grid
search may become computationally demanding as the number of candidate
vessels and intra-vessel position hypotheses increases. Furthermore, the
model-based estimator requires knowledge or calibration of the vascular
topology and relevant transport parameters. More computationally efficient,
hierarchical, or data-driven localization methods will thus be investigated in future work.

\subsection{Matched-Filter Baseline}
For comparison, we consider a normalized matched-filter (NMF) estimator
\cite{turin1960introduction, rangaswamy2002normalized, jakumeit2026matched}. Let $\Delta\mathbf y$ denote the
baseline-subtracted measured fluorescence sequence and
$\Delta\mathbf m(\mathcal L_{\mathrm{tum}})$ the  predicted
tumor-induced signature for candidate location
$\mathcal L_{\mathrm{tum}}$. The matched-filter estimate is
\begin{align}
&\hat{\mathcal L}_{\mathrm{tum,MF}} \nonumber\\
&=
\argmax_{\mathcal L_{\mathrm{tum}}\in\mathcal S}
\frac{
\Delta\mathbf y^{\mathsf T}
\boldsymbol{\Sigma}^{-1}
\Delta\mathbf m(\mathcal L_{\mathrm{tum}})
}{
\sqrt{
\Delta\mathbf y^{\mathsf T}
\boldsymbol{\Sigma}^{-1}
\Delta\mathbf y
}
\sqrt{
\Delta\mathbf m^{\mathsf T}(\mathcal L_{\mathrm{tum}})
\boldsymbol{\Sigma}^{-1}
\Delta\mathbf m(\mathcal L_{\mathrm{tum}})
}
},
\label{eq:matched_filter_localization}
\end{align}
For the constant-variance noise model used in the numerical evaluations, \(\boldsymbol{\Sigma}=\sigma^2\mathbf I\), the common noise-weighting factors cancel, reducing Eq.~\eqref{eq:matched_filter_localization} to the conventional normalized correlation between \(\Delta\mathbf y\) and \(\Delta\mathbf m(\mathcal L_{\mathrm{tum}})\).
This normalized correlation criterion measures the temporal-shape similarity between the observed and predicted tumor-induced signatures while removing differences in their overall amplitudes. We use normalized rather than unnormalized matched filtering because the candidate fluorescence templates generally have different energies; an unnormalized correlation would tend to favor higher-amplitude samples irrespective of whether their amplitudes are consistent with the observation. Normalization avoids this bias and provides a shape-based reference baseline. In contrast, the ML estimator exploits both the temporal
shape and the absolute amplitude of the received
fluorescence signal.

\subsection{Bistable-Activation Baseline and Resolvability Limits}
\label{sec:discussion}
Our CT approach addresses fundamental identifiability limitations of BA architectures, discussed in Section \ref{sect:introduction}. However, its localization performance remains subject to constraints imposed by network symmetry, receiver noise, and finite chemical memory, as discussed in the following.

\subsubsection{BA Model and Resolvability Limits}

The BA baseline follows the same MIGHT-based vascular
propagation model as our CT scheme, but its
activated state remains constant after tumor exit, i.e.,
\begin{align}
\alpha_{\mathrm{BA}}(\tau)
=
\alpha_{\mathrm{exit}},
\qquad \tau\geq 0,
\label{eq:ba_state}
\end{align}
while non-exposed polymersomes remain at
$\alpha_{\mathrm{base}}$.
Thus, the path-conditional BA density is given by
\begin{align}
f_{\rho,\alpha|k}^{\mathrm{BA}}(\rho,\alpha)
=
h_k(\rho)
\big[
&I_{\mathrm{enc},k}\delta(\alpha-\alpha_{\mathrm{exit}})
\nonumber\\
&+
(1-I_{\mathrm{enc},k})
\delta(\alpha-\alpha_{\mathrm{base}})
\big].
\label{eq:ba_joint_density}
\end{align}
Unlike CT, BA retains only tumor-exposure information
without encoding the elapsed time since tumor exit.
This leads to the following indistinguishability result.

\emph{Lemma 1 (BA indistinguishability):}
For any two candidate tumor-bearing vessels $V_i$ and $V_j$
that are traversed by the same set of Tx--Rx paths, i.e.,
\begin{equation}
\{k\in\mathcal K:V_i\in\mathcal V_k\}
=
\{k\in\mathcal K:V_j\in\mathcal V_k\},
\label{eq:ba_indistinguishability_condition}
\end{equation}
the predicted BA fluorescence signatures are identical for
any feasible tumor-exit positions $z_i$ and $z_j$, i.e.,
\begin{equation}
\mathbf m_{\mathrm{BA}}(V_i,z_i)
=
\mathbf m_{\mathrm{BA}}(V_j,z_j).
\end{equation}
Hence, BA cannot distinguish vessels traversed by
the same set of Tx--Rx paths or different tumor positions
within the same vessel, even in the absence of receiver noise. As shown later in Fig. \ref{fig:ct_pa_v2_v12_signatures} for two such vessels.

\subsubsection{CT Resolvability Limits}
Unlike BA, CT encodes post-tumor timing information and can resolve ambiguities arising from identical activated-path
sets. However, perfect resolvability is not guaranteed.
Under the receiver-noise-limited model of
Corollary~\ref{cor:receiver_limited_readout},
two distinct tumor locations $\mathcal L_1\neq\mathcal L_2$
are indistinguishable if
\begin{align}
\mathbf m(\mathcal L_1)
=
\mathbf m(\mathcal L_2).
\end{align}
For $\mathcal L_1=(V_i,z_i)$ and $\mathcal L_2=(V_j,z_j)$,
a sufficient condition for CT indistinguishability under the
adopted MIGHT model and the common recovery function implied
by Assumptions \ref{itm:A9} and \ref{itm:A10} is that, in addition to the path-set
equality condition in Eq.~\eqref{eq:ba_indistinguishability_condition}, the downstream propagation-time densities satisfy
\begin{equation}
h_{\mathrm d,k}(\tau;\mathcal L_1)
=
h_{\mathrm d,k}(\tau;\mathcal L_2),
\quad
\forall k\in\mathcal K_{\mathrm{tumor}}(V_i),\
\forall\tau>0.
\label{eq:ct_indistinguishability}
\end{equation}
Nonetheless, the sufficient condition for CT indistinguishability in
Eq.~\eqref{eq:ct_indistinguishability}, together with
Eq.~\eqref{eq:ba_indistinguishability_condition}, is more
restrictive than that for BA, as it additionally requires
identical downstream propagation-time densities.
Nonetheless, the above condition is sufficient, not necessary
for CT indistinguishability, since different
path-dependent contributions may produce identical
aggregate fluorescence signatures at the Rx.

In the presence of receiver noise, locations with similar
signatures become increasingly difficult to distinguish.
Moreover, as the tumor-to-Rx distance increases, the CT
state progressively approaches its physiological baseline,
reducing the remaining timing information and degrading
localization accuracy. These effects are investigated
numerically in Section~\ref{sect:evaluations}.

These limitations concern the single-Tx, single-Rx,
and single-timer architecture considered here.
To resolve these ambiguities, possible strategies include exploiting additional observation diversity through multiple Txs
or Rxs or agents with different recovery dynamics.
The design of such mechanisms is left for future work.
\section{Numerical Evaluations}
\label{sect:evaluations}

\begin{table}[t]
\centering
\caption{Baseline parameter values used for the CT-based localization simulations. 
}
\label{tab:single_path_parameter_values}
\scriptsize
\begin{tabular}{lll}
\toprule
\textbf{Parameters} & \textbf{Symbol} & \textbf{Value} \\
\midrule
\multicolumn{3}{l}{\textit{Physiological and tumor pH parameters \cite{schornack2003contributions,webb2011dysregulated}}} 
\\
Normal extracellular pH
& $\mathrm{pH}_\mathrm N$
& $7.4$ \\
Tumor extracellular pH
& $\mathrm{pH}_\mathrm T$
& $6.6$ \\
Reference post-tumor pH recovery timescale
& $\psi_\mathrm e$
& $20.0~\mathrm{s}$ \\
Reference pre-tumor pH transition timescale & $\psi_\mathrm a$
&$10.0~\mathrm{s}$\\
\midrule
\multicolumn{3}{l}{\textit{Polymersome and membrane parameters \cite{levine2008polymersomes, hua2024polymersomes}}} 
\\
Polymersome radius
& $r_{\mathrm{ps}}$
& $2.0~\mu\mathrm{m}$ \\
Area-to-volume ratio
& $A/V$
& $3/r_{\mathrm{ps}}=1.5~\mu\mathrm{m}^{-1}$ \\
Membrane apparent $\mathrm{pK}_{\mathrm a}$ & $\mathrm{pK}_{\mathrm a,\mathsf{Q}}$  
& $6.4$ \\
Minimum proton permeability
& $B_{\min}$
& $5\times 10^{-4}~\mu\mathrm{m/s}$ \\
Maximum proton permeability
& $B_{\max}$
& $1\times 10^{-1}~\mu\mathrm{m/s}$ \\
\midrule
\multicolumn{3}{l}{\textit{Carboxy-SNARF-5F optical reporter parameters \cite{thermofisher_snarf_2003}}} \\ 
Nominal apparent $\mathrm{pK}_{\mathrm a}$ 
& $\mathrm{pK}_{\mathrm a,\mathsf{S}}$
& $7.2$ \\
Excitation wavelength
& $\lambda_{\mathrm{ex}}$
& $488~\mathrm{nm}$ \\
Observation wavelength 
& $\lambda_0$
& $580~\mathrm{nm}$ \\
$\mathsf{SH}$ fluorescence intensity &$s^0_\mathrm H$ & $1.00$\\
$\mathsf{S^-}$ fluorescence intensity &$s^0_\mathrm D$ & $0.20$\\
\midrule
\multicolumn{3}{l}{\textit{Single-path vascular transport parameters}} \\
Mean path velocity
& $v$
& $2~\mathrm{mm/s}$ \\
Effective tumor segment length
& $M_{\textrm{tum}}$
& $240~\mathrm{mm}$ \\
Effective dispersion coefficient
& $D_{\mathrm{eff}}$
& $0.5~\mathrm{mm^2/s}$ \\
\midrule
\multicolumn{3}{l}{\textit{Receiver, population, and noise parameters }} \\
Transmitted polymersomes
& $N_{\mathrm{Tx}}$
& $2.5\times 10^6$ \\
Readout-window duration
& $\Delta t$
& $0.10~\mathrm{s}$ \\
Candidate distance grid spacing (single-path)
& $\Delta d$
& $0.10\,\mathrm{mm}$ \\
Candidate position grid spacing (multi-path)
& $\Delta z$
& $0.5\,\mathrm{mm}$ \\
\bottomrule
\end{tabular}
\end{table}

This section presents numerical evaluations of our CT-based localization framework. 
For the external pH experienced by a polymersome, we use the following acidification--recovery profile, whose general form is given in Eq. \eqref{eq:pHe_profile}, 
\begin{align}
    &\mathrm{pH}_{\mathrm e}(t)\nonumber\\
    &=\begin{cases}
        \mathrm{pH}_\mathrm N + (\mathrm{pH}_\mathrm T-\mathrm{pH}_\mathrm N)e^{-(t_\mathrm a-t)/\psi_\mathrm a}, & t<t_\mathrm a,\\
        \mathrm{pH}_\mathrm T, & t_\mathrm a \le t < t_\mathrm r,\\
        \mathrm{pH}_\mathrm N + (\mathrm{pH}_\mathrm T-\mathrm{pH}_\mathrm N)e^{-(t-t_\mathrm r)/\psi_\mathrm e}, & t\ge t_\mathrm r,
    \end{cases}
    \label{eq:ph_evolution_exp}
\end{align}
where \(t_\mathrm a\) and \(t_\mathrm r\) denote the nominal entry and exit times of the effective tumor region, respectively, while \(\psi_\mathrm a\) and \(\psi_\mathrm e\) provide a phenomenological description of the reference exposure transitions. Under \ref{itm:A10}, the nominal post-tumor timescale \(\psi_\mathrm e\) is common to all candidate tumor locations.
Note that we model slower post-tumor recovery through
$\psi_\mathrm{e}>\psi_\mathrm{a}$, motivated by (i) the downstream transport of
tumor-released protons and (ii) the possibility of engineering
polymersomes with higher proton permeability under acidic
conditions than under physiological conditions.

\paragraph*{Receiver-noise model}
The receiver observations follow the Gaussian model
in Eq.~\eqref{eq:receiver_limited_gaussian},
with independent noise samples
$\omega_l\sim\mathcal N(0,\sigma_\Omega^2)$.
The receiver-noise variance is independent of
the observation window and tumor location.

To assess the validity of the receiver-noise-limited
approximation in
Corollary~\ref{cor:receiver_limited_readout},
we numerically evaluate the population-induced
covariance
$\boldsymbol{\Sigma}_{\mathrm{pop}}
(\mathcal L_{\mathrm{tum}})
=\boldsymbol{\Sigma}(\mathcal L_{\mathrm{tum}})
-\sigma_\Omega^2\mathbf I_L$
using Eq.~\eqref{eq:full_readout_covariance}
over all candidate tumor locations.
We adopt a $2\%$ tolerance, requiring
\begin{align}
\max_{\mathcal L_{\mathrm{tum}}\in\mathcal S}
\frac{
\|\boldsymbol{\Sigma}_{\mathrm{pop}}
(\mathcal L_{\mathrm{tum}})\|_2
}{\sigma_\Omega^2}
\leq 0.02,
\label{eq:noise_threshold}
\end{align}
where $\|\cdot\|_2$ denotes the matrix spectral norm.
For the considered vascular network, the maximum
numerically evaluated spectral norm is approximately
$5.06\times10^3$~a.u.$^2$, yielding
$\sigma_\Omega\gtrsim500$~a.u., where a.u. stands for arbitrary units.
In our considered multi-path noise-sweep
evaluations in Fig.~\ref{fig:ml_mf_vessel_accuracy}
we have $\sigma_\Omega\geq900$~a.u.,
where the population-induced covariance contributes
at most $0.625\%$ of the receiver-noise variance.

Since experimentally calibrated receiver-noise
measurements are unavailable, we define the
reference SNR relative to the model-predicted
no-tumor response as
\begin{align}
\mathrm{SNR}_{0}
=
20\log_{10}
\left(
\frac{\max_l \overline{Y}_{\mathrm{Rx}}^{(0)}(t_l)}
{\sigma_\Omega}
\right),
\label{eq:baseline_snr}
\end{align}
where $\overline{Y}_{\mathrm{Rx}}^{(0)}(t_l)$
denotes the noiseless no-tumor receiver signal.

For the vascular network in
Fig.~\ref{fig:k_path_network_schematic},
$\max_l\overline{Y}_{\mathrm{Rx}}^{(0)}(t_l)
\approx3.66\times10^3$~a.u.,
giving $\sigma_\Omega\approx1150$~a.u.
at $\mathrm{SNR}_0=10$~dB.
At this operating point, the maximum
population-induced diagonal variance and
off-diagonal covariance magnitude are
approximately $0.377\%$ and $0.00109\%$
of $\sigma_\Omega^2$, respectively,
further supporting the receiver-noise-limited
approximation.

For the single-path case with $M=1500$~mm,
$\max_l\overline{Y}_{\mathrm{Rx}}^{(0)}(t_l)
\approx3.71\times10^3$~a.u.,
giving $\sigma_\Omega\approx1170$~a.u.
at $10$~dB. We use the rounded value
$\sigma_\Omega=1200$~a.u., which also
satisfies the $2\%$ tolerance.
The reference SNR characterizes the receiver
operating condition rather than the
tumor-induced localization signal, whose
SNR remains location-dependent.

Unless stated otherwise, the Rx observation times are uniformly spaced as
\begin{align}
t_l=t_{\mathrm{start}}+(l-1)\Delta t,\qquad l=1,\ldots,L,
\end{align}
with $t_{\mathrm{Tx}}=0$, $t_{\mathrm{start}}=0$, and sampling interval
$\Delta t=0.1\,\mathrm{s}$. Hence, successive readout windows
$\mathcal W_l=[t_l,t_l+\Delta t)$ are contiguous and non-overlapping.
The same observation schedule is used for all candidate tumor locations.

In this work, we assume that the network parameters are
known to the ML estimator.\footnote{For unknown network
geometry, pilot signals or medical imaging may be used
for network identification, which is beyond the scope
of this work.}
Unless stated otherwise, the parameter values in Tables \ref{tab:single_path_parameter_values} and \ref{tab:k_path_parameters} are physically motivated but illustrative, and are selected to demonstrate the key characteristics of our CT approach.
The adopted $\mathrm{pK}_{\mathrm{a},S}=7.2$ is the nominal
apparent dissociation constant of carboxy-SNARF-5F \cite{thermofisher_snarf_2003},
while the fluorescence coefficients $s_\mathrm H^0$ and
$s_\mathrm D^0$ are illustrative. These parameters require
experimental calibration under the actual lumen and
receiver conditions.
The simulation scripts will be made available in an
open-access GitHub repository.
We first evaluate the proposed model in a single-vessel
scenario and then extend the analysis to a $K$-path network.

\begin{figure}
    \centering
    \includegraphics[width=0.99\linewidth]{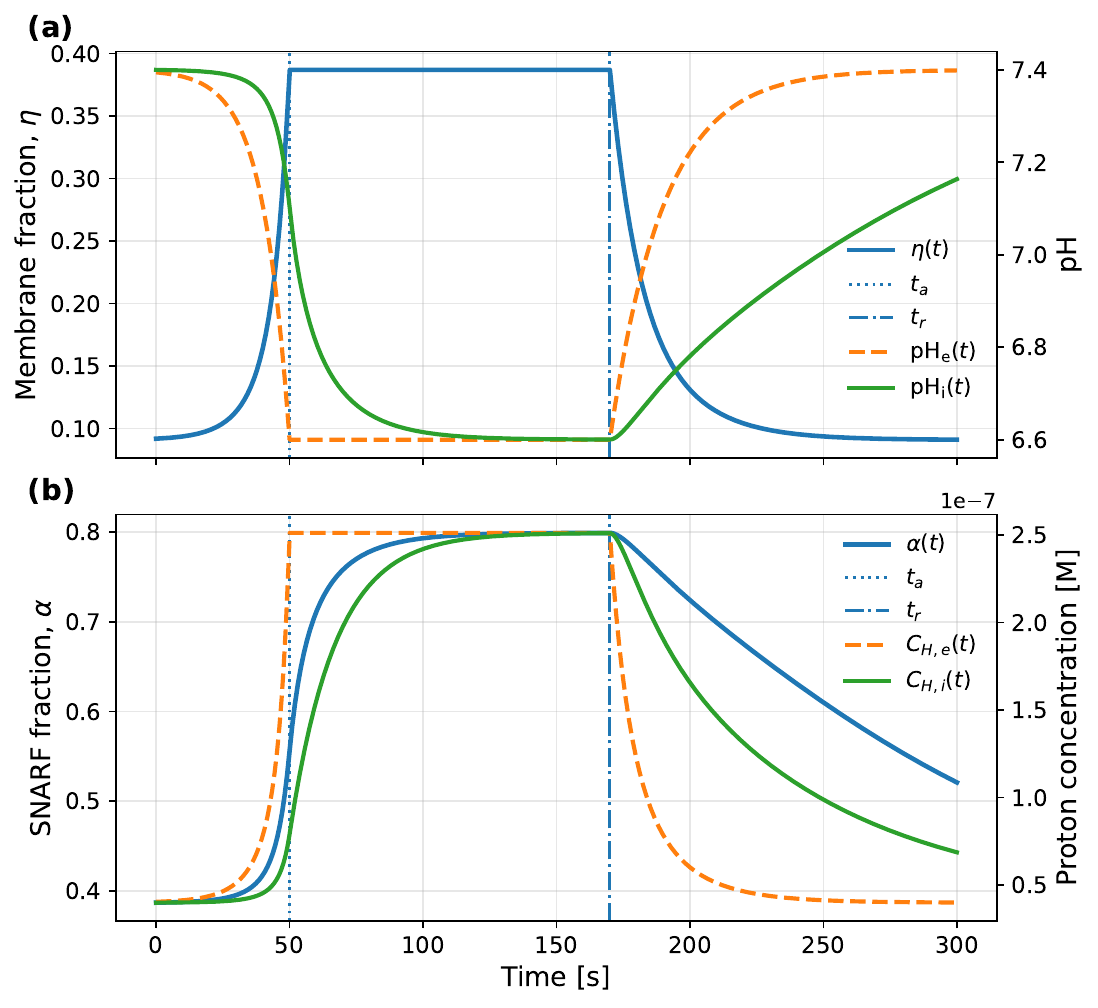}
\caption{
CT activation and recovery dynamics for a
SNARF-loaded polymersome.
(a) Membrane protonation fraction $\eta(t)$ together with the
extracellular and lumen pH profiles, $\mathrm{pH}_\mathrm e(t)$ and $\mathrm{pH}_\mathrm i(t)$.
(b) SNARF protonated fraction $\alpha(t)$ together with the
extracellular and lumen proton concentrations, $C_\mathrm{H,e}(t)$
and $C_\mathrm{H,i}(t)$. During tumor exposure, the lumen state
approaches the tumor-induced equilibrium, such that activation
is effectively saturated at tumor exit $t_\mathrm r$. After $t_\mathrm r$,
the extracellular environment exponentially returns toward
physiological conditions, while the lumen proton concentration
and SNARF protonation state recover more slowly. 
}
    \label{fig:chemical_timer_profiles2}
\end{figure}

\subsection{Single-Path Tumor Localization}

In the single-path case, we consider a vessel \(V\) of length \(M\) connecting the Tx to the Rx, with tumor location represented by the downstream tumor-exit distance \(d\), i.e., \(\mathcal L_{\mathrm{tum}}=d\). We use an effective tumor length \(M_{\mathrm{tum}}=240\,\mathrm{mm}\) to illustrate the proof-of-concept activation-saturation regime; this value is not intended to represent a physiological tumor diameter. 

Before evaluating the performance of the ML localization estimator, we visualize the considered network and the resulting fluorescence dynamics predicted by our CT framework.
We also investigate the impact of Rx placement on localization performance, highlighting the trade-off introduced by the finite chemical-memory duration of the timer.

\subsubsection{Dynamics of a Polymersome}

Fig.~\ref{fig:chemical_timer_profiles2} illustrates the activation and recovery dynamics of a SNARF-loaded polymersome along a tumor-bearing path. The extracellular pH $\mathrm{pH}_\mathrm e(t)$ follows Eq.~\eqref{eq:ph_evolution_exp}, with $t_\mathrm a=50\,\mathrm{s}$ and $t_\mathrm r=170\,\mathrm{s}$ chosen to illustrate saturated activation before tumor exit. As $\mathrm{pH}_\mathrm e(t)$ decreases, the membrane protonated fraction $\eta(t)$ and proton permeability $\beta_\mathrm H(t)$ increase according to Eqs.~\eqref{eq:protonated_fraction} and \eqref{eq:permeability_theta}, respectively. The extracellular proton concentration $C_{\mathrm {H,e}}(t)$ is obtained from Eq.~\eqref{eq:conc_and_ph}, while the lumen concentration $C_{\mathrm{H,i}}(t)$ is computed by numerically solving Eq.~\eqref{eq:unbuffered_chi_dynamics} using SciPy's \texttt{RK45} integrator \cite{dormand1980family,2020SciPy-NMeth}, with $C_{\mathrm {H,i}}(0)=10^{-\mathrm{pH}_\mathrm N}$.

Due to finite membrane transport, $C_{\mathrm{H,i}}(t)$ lags behind $C_{\mathrm{H,e}}(t)$, resulting in delayed lumen-pH dynamics, computed using Eq.~\eqref{eq:lumen_ph_from_proton_concentration} and shown in Fig.~\ref{fig:chemical_timer_profiles2}(a). The corresponding SNARF protonated fraction $\alpha(t)$, obtained from Eq.~\eqref{eq:alpha_chi}, increases during tumor exposure and gradually decays after tumor exit, as shown in Fig.~\ref{fig:chemical_timer_profiles2}(b). As the extracellular pH recovers, $\eta(t)$ and $\beta_\mathrm H(t)$ return toward their physiological values, while the lumen state relaxes more slowly. This delayed recovery constitutes the CT memory used for downstream localization.

\begin{figure}
    \centering
    \includegraphics[width=0.99\linewidth]{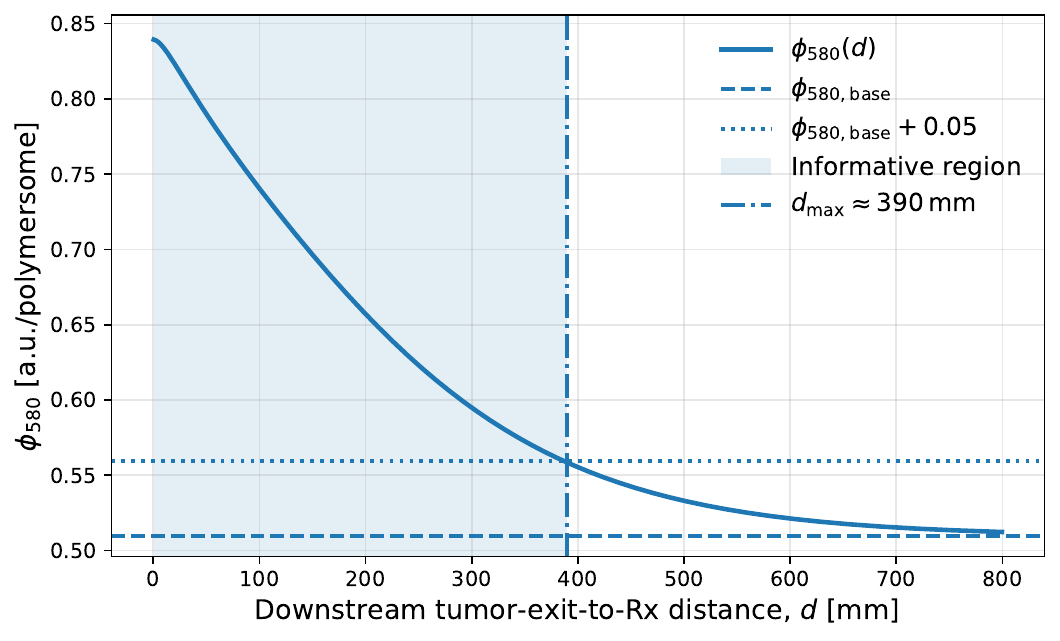}
\caption{Expected per-polymersome fluorescence response
$\phi_{580}(d)$ at the scalar readout wavelength
$\lambda_0=580\,\mathrm{nm}$ as a function of the downstream
tumor-exit-to-Rx distance $d$, for a total path length
$M=1500\,\mathrm{mm}$. The physiological baseline
$\phi_{580,\mathrm{base}}$ corresponds to the recovered CT state, while $\phi_{580,\mathrm{base}}+\epsilon_\phi$, with
$\epsilon_\phi=0.05$, defines the minimum fluorescence contrast required
for an informative timer readout. The shaded region denotes receiver
locations satisfying this criterion. As the post-tumor distance
increases, the polymersome state progressively recovers toward
physiological equilibrium and $\phi_{580}(d)$ approaches the baseline.
The resulting maximum informative downstream distance is
$d_{\max}\approx 390\,\mathrm{mm}$.}
\label{fig:rx_placement}
\end{figure}

\subsubsection{Chemical-Memory Range}
The finite chemical memory of the timer imposes a limit on how far
downstream the Rx can be placed while still observing a sufficiently
distinct tumor-induced chemical state. Fig.~\ref{fig:rx_placement}
shows the expected scalar fluorescence per polymersome at
$\lambda_0=580\,\mathrm{nm}$ as a function of the downstream
tumor-exit-to-Rx distance $d$, for a total path length of
$M=1500\,\mathrm{mm}$. For each candidate distance, the fluorescence
response is evaluated at the receiver window having the largest arrival
probability.

Immediately after tumor exit, the polymersomes retain a strongly
acidified lumen state and the resulting fluorescence is clearly
separated from the physiological baseline
$\phi_{580,\mathrm{base}}$. As $d$ increases, the polymersomes experience
a longer post-tumor recovery time. Their lumen proton concentration and
SNARF protonated fraction progressively return toward their
physiological values, causing $\phi_{580}(d)$ to decrease monotonically
toward $\phi_{580,\mathrm{base}}$.

To define an illustrative informative receiver-placement region, we
require a minimum per-polymersome fluorescence contrast relative to the
physiological baseline,
\begin{align}
\left|
\phi_{580}(d)-\phi_{580,\mathrm{base}}
\right|
\geq \epsilon_\phi ,
\label{eq:rx_placement_contrast}
\end{align}
where \(\epsilon_\phi\) denotes the minimum fluorescence separation
required for the CT response to be considered distinguishable
from baseline. In Fig.~\ref{fig:rx_placement}, we set
\(\epsilon_\phi=0.05\). For the considered physiological baseline,
\(\phi_{580,\mathrm{base}}\approx0.509\), such that this threshold
corresponds to a fluorescence deviation of approximately
$
\frac{\epsilon_\phi}{\phi_{580,\mathrm{base}}}
\approx 9.8\%
$
relative to the baseline response. Note that the threshold is used as an
illustrative minimum relative contrast and not as an experimentally
calibrated detector-sensitivity threshold.

The maximum downstream distance satisfying
Eq.~\eqref{eq:rx_placement_contrast} is denoted by \(d_{\max}\). For the
nominal parameters, the resulting informative range extends to
approximately \(d_{\max}\approx390\,\mathrm{mm}\). 
Hence, the shaded
region \(0<d\lesssim d_{\max}\) represents the informative
receiver-placement range. Within this region, the polymersomes retain
sufficient chemical memory to produce a fluorescence response that
remains distinguishable from the physiological baseline. Beyond
\(d_{\max}\), post-tumor recovery reduces the remaining fluorescence
contrast below the prescribed threshold. This illustrates the
receiver-placement constraint: increasing the downstream distance provides
more post-tumor transport time, but simultaneously erodes the chemical
memory available for localization.

\begin{figure}
    \centering
    \includegraphics[width=0.99\linewidth]{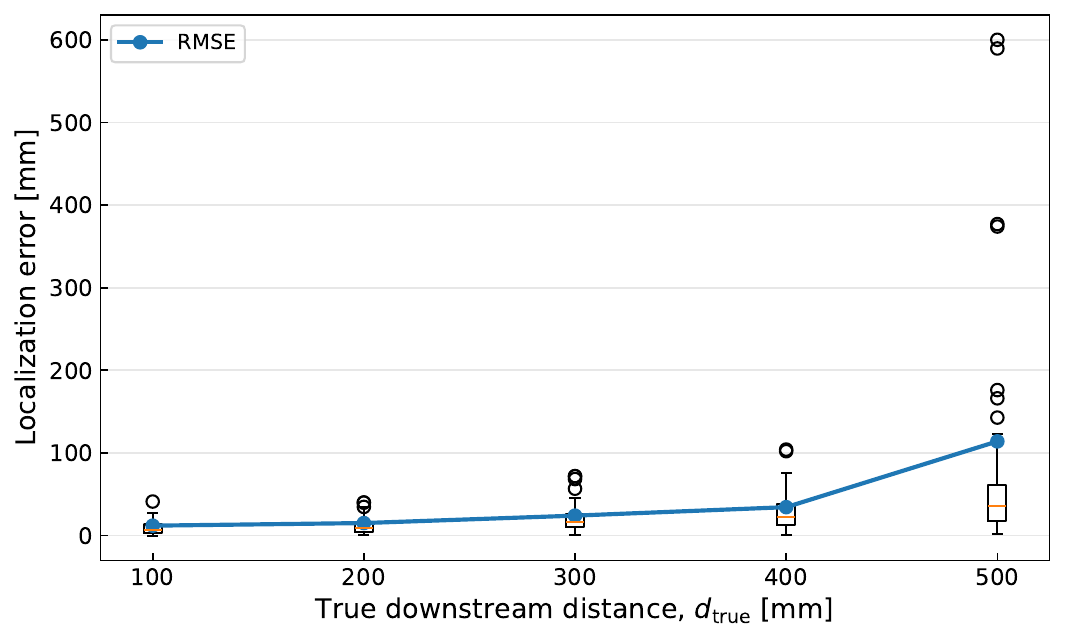}
\caption{
Single-path tumor-localization performance as a function of the true
downstream tumor-exit-to-Rx distance $d_{\mathrm{true}}$ for a fixed
Tx--Rx path length $M=1500\,\mathrm{mm}$ and receiver-noise standard
deviation $\sigma_{\Omega}=1200\,\mathrm{a.u.}$
For each distance, $N_{\mathrm{MC}}=100$ independent noisy receiver
observations are generated, and the tumor distance is estimated using
the ML estimator.
The boxplots show the distribution of the absolute localization error
$|\hat d-d_{\mathrm{true}}|$, while the solid line with markers shows
the RMSE.
Localization accuracy progressively degrades with increasing
post-tumor transport distance as the CT state relaxes
toward its physiological baseline and the location-dependent
fluorescence signatures become less distinguishable.
}
\label{fig:rmse_vs_distance_boxplot}
\end{figure}

\subsubsection{Tumor Localization}
Fig.~\ref{fig:rmse_vs_distance_boxplot} evaluates the single-path localization
performance as a function of the true downstream tumor-exit-to-Rx
distance $d_{\mathrm{true}}$ for a fixed total path length
$M=1500\,\mathrm{mm}$.
We consider
$d_{\mathrm{true}}\in\{100,200,300,400,500\}\,\mathrm{mm}$.
For each distance, $N_{\mathrm{MC}}=100$ independent noisy receiver
observations are generated using $\sigma_{\Omega}=1200\,\mathrm{a.u.}$,
and the downstream tumor distance is estimated using the ML estimator.
The boxplots show the distribution of the absolute localization error
\begin{align}
e_{\mathrm{abs}}
=
\left|\hat d-d_{\mathrm{true}}\right|,
\end{align}
while the overlaid curve shows the corresponding root-mean-square error
(RMSE).

The results show a clear degradation in localization accuracy as the
downstream tumor-to-Rx distance increases. For tumors close to the Rx,
the CT state retains sufficient contrast from its
physiological baseline, which results in small localization errors.
As $d_{\mathrm{true}}$ increases, the longer post-tumor recovery time
reduces the distinguishability of fluorescence signatures associated
with neighboring candidate distances relative to the receiver noise.
Consequently, both the RMSE and the spread of localization errors
increase, particularly at the largest considered distances.
This trend is consistent with the finite informative range identified
in Fig.~\ref{fig:rx_placement}, beyond which the loss of chemical
memory makes the inverse localization problem increasingly
ill-conditioned. Thus, the results demonstrate that the finite
chemical memory of the timer \emph{limits} the downstream range over which accurate tumor localization is possible.

\begin{figure*}
    \centering
    \includegraphics[width=0.99\linewidth]{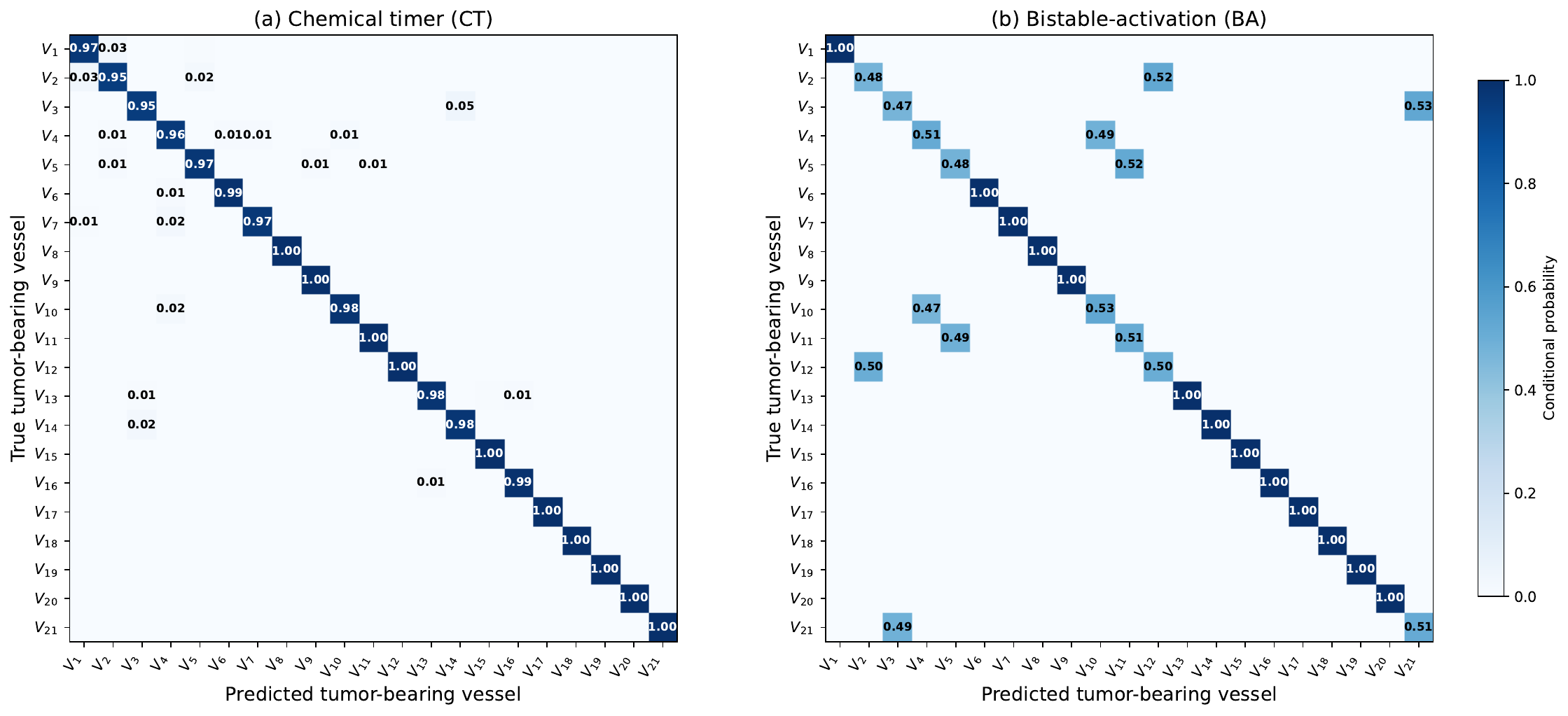}
\caption{
Vessel-level confusion matrices for
(a) the proposed CT scheme and
(b) the BA baseline at
$\sigma_\Omega=1150$~a.u., corresponding to approximately
$10$~dB reference SNR.
The probabilities are obtained from the full joint $(V_h,z_h)$
estimator, marginalized over the estimated position and averaged over
eight true tumor-exit positions.
The CT scheme retains high vessel-identification accuracy, whereas
BA exhibits substantial ambiguity between vessels with identical activated-path fingerprints.
}
\label{fig:ct_pa_vessel_confusion}
\end{figure*}

\begin{table}[t]
\centering
\tiny
\caption{
Vessel-level transport parameters for the
21-vessel, 9-path CT localization network from Fig. \ref{fig:k_path_network_schematic}.
Here, $M_i$ [mm], $r_i$ [$\mu$m], $v_i$ [mm/s] and
$w_i$ denote the
vessel length, vessel radius, average flow velocity and
local flow-splitting weights, respectively.
The vessel velocities and flow-splitting weights
are calculated using the hydraulic model in MIGHT,
with an inlet--outlet pressure difference of
$10$~kPa and fluid viscosity of $10^{-3}$~Pa\,s.
The effective axial dispersion coefficient is
set to $D_{\mathrm{eff},i}=0.08$~mm$^2$/s.
}
\label{tab:k_path_parameters}
\resizebox{\columnwidth}{!}{
\begin{tabular}{lrrrrr}\toprule
Vessel & $M_i$ [mm] & $r_i$ [$\mu$m] &
$v_i$ [mm/s] & $w_i$ \\ 
\midrule
V1  & 155 & 66.5 & 4.994 & 1.00 \\
V2  & 100 & 44.5 & 4.665 & 0.42  \\
V3  & 180 & 59.5 & 3.629 & 0.58 \\
V4  & 120 & 37.5 & 2.890 & 0.44\\
V5  & 85  & 44.0 & 2.672 & 0.56  \\
V6  & 105 & 31.5 & 2.415 & 0.59\\
V7  & 70  & 26.0 & 2.468 & 0.41 \\
V8  & 95  & 37.0 & 1.888 & 0.5  \\
V9  & 85  & 36.0 & 1.997 & 0.5  \\
V10 & 75  & 38.5 & 2.742 & 1.00  \\
V11 & 90  & 33.0 & 4.750 & 1.00  \\
V12 & 55  & 40.0 & 5.773 & 1.00 \\
V13 & 150 & 61.0 & 2.184 & 0.65  \\
V14 & 105 & 39.0 & 3.016 & 0.35\\
V15 & 100 & 46.0 & 2.630 & 0.69  \\
V16 & 110 & 31.5 & 2.595 & 0.31  \\
V17 & 50  & 64.5 & 2.470 & 1.00  \\
V18 & 85  & 43.5 & 3.035 & 0.56  \\
V19 & 110 & 33.0 & 4.161 & 0.44  \\
V20 & 75  & 38.5 & 5.612 & 1.00 \\
V21 & 100 & 48.5 & 5.462 & 1.00 \\
\bottomrule
\end{tabular}%
}
\end{table}

\subsection{$K$-Path Tumor Localization}

We next evaluate the proposed localization framework in the
topologically complex $K$-path vascular network shown in
Fig.~\ref{fig:k_path_network_schematic}. The network consists
of $21$ directed vessel segments, $V_1,\ldots,V_{21}$,
forming $K=9$ distinct Tx--Rx paths.
Unlike the single-path case, the tumor location is represented
by the joint vessel--position pair $\mathcal{L}_{\mathrm{tum}}$,
defined in Eq.~\eqref{eq:tumor_location_definition}.

The vessel parameters are listed in
Table~\ref{tab:k_path_parameters}.
We consider a synthetic vascular network with a fixed
topology and heterogeneous vessel geometries.
The vessel lengths and radii are selected within
$M_i\in[50,180]$~mm and
$r_i\in[25,70]$~$\mu$m, respectively.
The vessel diameters are comparable to
those of larger arterioles and venules
\cite{pittman2016regulation},
while the lengths represent effective transport distances
rather than individual anatomical vessel segments.
The selected vessel geometries are illustrative and
are not intended to represent a specific physiological
vascular network.
Following the MIGHT model, vessel flow rates are calculated
from the specified vessel lengths, radii, and inlet--outlet
pressure difference using Hagen--Poiseuille flow and
flow conservation at each junction.
The resulting flow rates determine the vessel velocities
and local flow-splitting weights $w_i$.
The transition probability from vessel $V_j$ to an
outgoing vessel $V_i$ is given by
\begin{align}
q_{j\to i}
=
\frac{Q_i}
{\displaystyle\sum_{m:\,V_j\to V_m}Q_m}
=w_i,
\end{align}
where $Q_i$ denotes the volumetric flow rate in vessel $V_i$.
For a junction with only one outgoing vessel,
the transition probability is unity.

Under Assumptions~\ref{itm:A9} and \ref{itm:A10}, we consider
an idealized activation-saturated CT regime
with a common recovery function $\Gamma$ for all candidate
tumor locations. The location dependence of the received
signals arises from the tumor-encountering paths and their
propagation-time distributions.
A fixed tumor-segment length of $M_{\mathrm{tum}}=10$~mm
is assumed for all candidate vessels, restricting the
tumor-exit position to $M_{\mathrm{tum}}\leq z_h\leq M_h$.
All tumor-exposed polymersomes are assumed to leave the tumor
in the same saturated equilibrium state,
$C_{\mathrm{H,i}}(t_r)=C_{\mathrm{H,e,T}}$ and
$\alpha_{\mathrm{exit}}=\alpha_{\mathrm{eq,T}}$.
Thus, the tumor-segment length determines the feasible
localization domain, while the subsequent timer state
depends only on the post-tumor propagation time.
This allows us to isolate localization information arising
from vascular topology and downstream transport geometry.
This idealized fast-activation regime requires kinetics
sufficiently rapid relative to the tumor residence time;
the nominal kinetic parameters in Table~\ref{tab:single_path_parameter_values} are not
assumed to achieve saturation over the multi-path
tumor residence times.

For the numerical implementation, the tumor-exit coordinate
$z_h$ is discretized with a uniform spacing of
$\Delta z=0.5$~mm over $[M_{\mathrm{tum}},M_h]$,
including the vessel outlet.
The normalized grid spacing $\Delta z/M_h$
 depends on the vessel length.
For vessel identification, the true tumor-exit positions
are selected at
$z_h/M_h\in\{0.2,0.3,\ldots,0.9\}$,
and the confusion probabilities are averaged over these
positions.
For each observation, the ML estimator in
Eq.~\eqref{eq:ml_weighted_least_squares}
searches the complete set of candidate vessel--position
pairs to jointly estimate the tumor-bearing vessel
and its intra-vessel position.

\subsubsection{Vessel-Identification Performance}
We first evaluate how reliably the ML estimator identifies
the tumor-bearing vessel when the intra-vessel tumor position
is unknown. For each true vessel $V_i$, the normalized true
tumor-exit position is evaluated over
$\mathcal{Z}_{\mathrm{true}}
=
\left\{
0.2,\,0.3,\,0.4,\,0.5,\,
0.6,\,0.7,\,0.8,\,0.9
\right\}$,
such that
$
\frac{z_{i,\nu}}{M_i}
\in
\mathcal{Z}_{\mathrm{true}},
\nu=1,\ldots,8.$
The eight tested true positions are assigned equal weight.
For each true vessel--position pair, $N_{\mathrm{MC}}=100$
independent noisy receiver observations are generated using the
receiver-noise standard deviation $\sigma_{\Omega}=1150~\mathrm{a.u.}$
For visual clarity, the numerical annotations in the confusion matrix are rounded to two decimal places using a sum-preserving rounding scheme, ensuring that the displayed probabilities in each row sum to unity. Annotations that round to zero are omitted, while the heatmap colors are based on the original Monte Carlo probabilities without any modification or renormalization.

Since the estimator returns the complete joint estimate
$(\hat V_h,\hat z_h)$, the vessel-level performance is obtained
by marginalizing over the estimated intra-vessel position and
then averaging over the eight considered true positions. Thus,
\begin{align}
&\Pr(\hat V_h=V_j\mid V_h=V_i)\nonumber \\
&=
\frac{1}{8}
\sum_{\nu=1}^{8}
\Pr\!\left(
\hat V_h=V_j
\,\middle|\,
V_h=V_i,z_h=z_{i,\nu}
\right).
\label{eq:vessel_marginal_confusion}
\end{align}
Here, each conditional probability already includes all
estimated intra-vessel positions associated with vessel $V_j$.
Consequently, each row of the resulting vessel-level confusion
matrix sums to one.

Fig.~\ref{fig:ct_pa_vessel_confusion}(a) shows that the CT confusion
matrix is strongly concentrated along the main diagonal at the
considered $10$~dB operating point.
All vessels are identified with probabilities of at least
approximately $0.95$, with several reaching unity.
The lowest correct-identification probabilities,
approximately $0.95$, occur for $V_2$ and $V_3$.
These results demonstrate that the location-dependent
CT signatures provide highly reliable
vessel identification even in the presence of
receiver noise.

\begin{figure}
    \centering
    \includegraphics[width=0.99\linewidth]{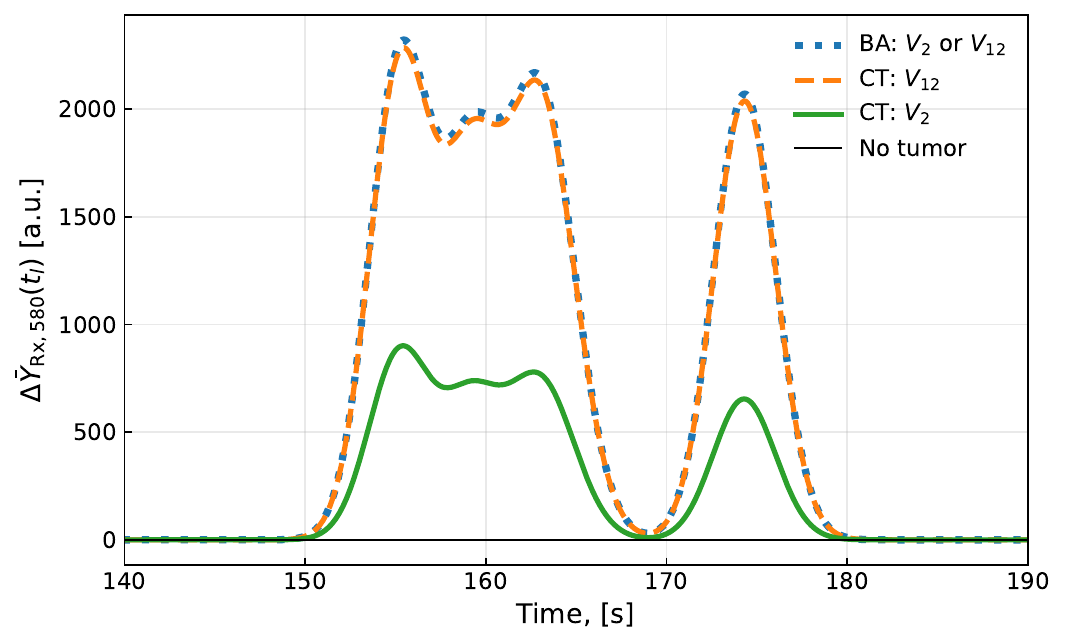}
\caption{
Received fluorescence signatures for the representative
ambiguous vessel pair $(V_2,V_{12})$ under the proposed CT scheme and the BA baseline.
For BA, $V_2$ and $V_{12}$ produce identical receiver signatures
because they activate the same Tx--Rx path set and the activated state
is independent of the post-tumor propagation time.
In contrast, the continuously evolving CT state results in distinct
receiver responses for $V_2$ and $V_{12}$ due to their different
downstream propagation times. The no-tumor response is shown as a
reference.
}
\label{fig:ct_pa_v2_v12_signatures}
\end{figure}

\subsubsection{Comparison with BA}

To highlight the contribution of the post-tumor timer dynamics, we compare
the proposed CT scheme with the BA baseline, defined by Eq.~\eqref{eq:ba_state} in Section \ref{sec:discussion}.
Fig.~\ref{fig:ct_pa_vessel_confusion}(b) shows the BA performance
under the same receiver-noise and Monte Carlo settings.
For BA hypotheses producing identical receiver signatures,
estimation ties are resolved uniformly among the
indistinguishable vessels, avoiding bias toward
any particular candidate ordering.
Ambiguities arise for the pairs
$(V_2,V_{12})$, $(V_3,V_{21})$, $(V_4,V_{10})$,
and $(V_5,V_{11})$, whose estimation probabilities
are approximately split between the two vessels. 
As a result, these vessels activate the same Tx--Rx path
sets and are indistinguishable from bistable exposure
information alone.

This is illustrated for the vessel pair $(V_2,V_{12})$ in
Fig.~\ref{fig:ct_pa_v2_v12_signatures}. The two vessels produce the same
BA receiver signature, whereas the CT responses differ because the CT
state continues to evolve during downstream propagation. The resulting
dependence on the post-tumor propagation time resolves the path-set
ambiguity and enables stronger vessel discrimination, as observed in
Fig.~\ref{fig:ct_pa_vessel_confusion}(a).

Moreover, the BA baseline provides no intra-vessel localization information,
since $\alpha_{\mathrm{BA}}(\tau)=\alpha_{\mathrm{exit}}$ is independent
of the tumor-to-Rx propagation time. Hence, different tumor-exit
positions within the same vessel produce identical BA states, whereas
the evolving CT state retains the timing information required for
intra-vessel localization.

\begin{figure}
    \centering
    \includegraphics[width=0.99\linewidth]{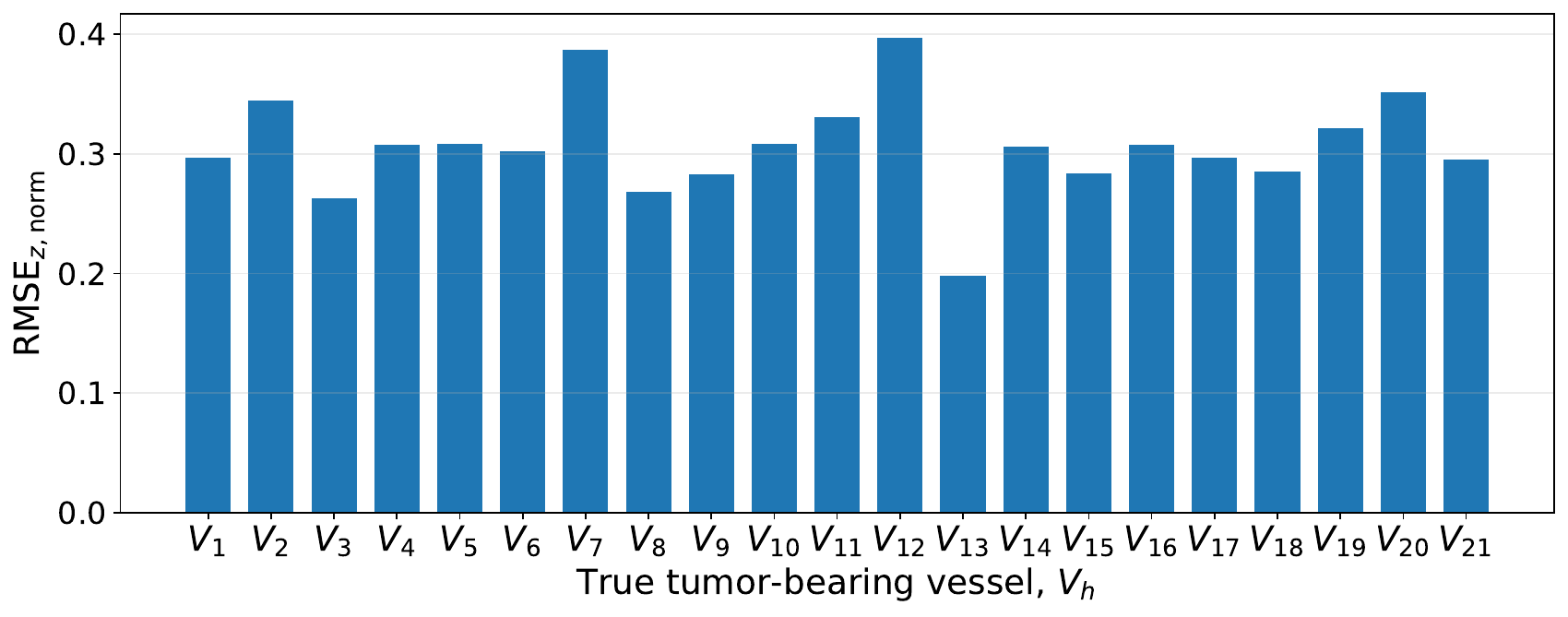}
\caption{
Normalized intra-vessel localization RMSE of the full joint ML estimator for
$\sigma_{\Omega}=1150$~a.u. The RMSE is computed conditional on correct
identification of the tumor-bearing vessel and is normalized by the length
$M_h$ of the corresponding vessel. The results quantify the
remaining uncertainty in the estimated intra-vessel tumor-exit position
after the vessel identity has been correctly determined.
}
\label{fig:full_joint_intravessel_rmse}
\end{figure}

\subsubsection{Intra-Vessel Localization Performance}
To further quantify the intra-vessel localization performance, Fig.~\ref{fig:full_joint_intravessel_rmse} shows the normalized position RMSE of the full joint ML estimator at $\sigma_{\Omega}=1150$~a.u. The RMSE is evaluated conditional on correct vessel identification, i.e.,
\begin{align}
    \mathrm{RMSE}_{z,\mathrm{norm}}
=
\sqrt{
\mathbb{E}\!\left[
\left(
\frac{\hat z_h-z_h}{M_h}
\right)^2
\middle|
\hat V_h=V_h
\right]},
\end{align}
and isolates the remaining uncertainty in the estimated tumor position once the tumor-bearing vessel has been correctly identified. The results show that the intra-vessel localization accuracy varies across the vascular network. 
For most vessels, the normalized RMSE lies between
approximately $0.26$ and $0.33$, while larger errors
are observed for $V_7$ and $V_{12}$, with normalized
RMSEs of about $0.39$ and $0.40$, respectively.
In contrast, $V_{13}$ exhibits the lowest error,
with a normalized RMSE of approximately $0.20$.
These differences arise because changes in \(z_h\) alter the post-tumor propagation-time distribution and, consequently, the degree of SNARF recovery before reception. 
Hence, even when the vessel identity can be recovered correctly, accurately resolving the tumor position within that vessel can remain challenging at the considered receiver-noise level.

\subsubsection{Comparison with Matched-Filter Baseline}
Finally, we compare the ML estimator with the NMF baseline.
For each candidate location $\mathcal L_{\mathrm{tum}}$, we evaluate the
constant-variance specialization of the NMF criterion in
Eq.~\eqref{eq:matched_filter_localization}, i.e., the cosine similarity
between $\Delta\mathbf y$ and
$\Delta\mathbf m(\mathcal L_{\mathrm{tum}})$, and select the candidate
with the largest score. Both estimators are evaluated over the same
candidate set and using the same Monte Carlo receiver observations.
For either estimator, the vessel-identification accuracy for a given
true tumor location is computed as
\begin{align}
P_{\mathrm{vessel}}
=
\frac{1}{N_{\mathrm{MC}}}
\sum_{n=1}^{N_{\mathrm{MC}}}
\mathbbm{1}
\left\{
\hat V_h^{(n)}=V_h
\right\},
\end{align}
where $\mathbbm{1}\{\hat V_h^{(n)}=V_h\}$ equals one if the
tumor-bearing vessel is correctly identified in the $n$-th Monte Carlo
realization and zero otherwise. 

\begin{figure}
    \centering
    \includegraphics[width=0.99\linewidth]{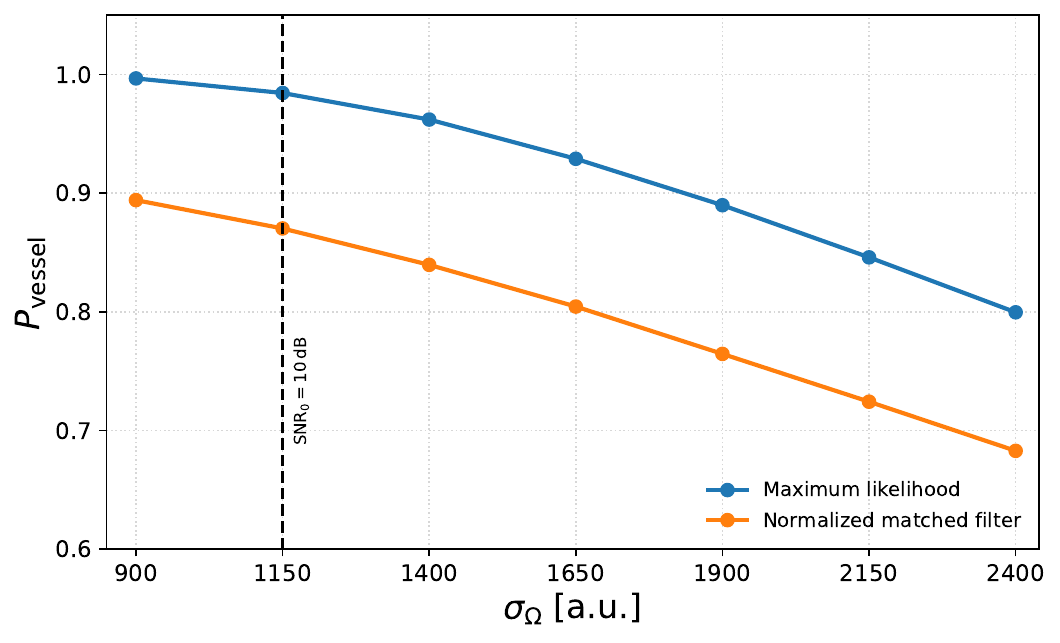}
\caption{
Vessel-identification accuracy of the ML estimator and the
NMF baseline versus receiver-noise standard deviation
$\sigma_{\Omega}$. Both estimators are evaluated using the same
candidate set and Monte Carlo observations.
}
\label{fig:ml_mf_vessel_accuracy}
\end{figure}

Fig.~\ref{fig:ml_mf_vessel_accuracy} compares the vessel-identification accuracy of the proposed
ML estimator and the NMF baseline as a function of the receiver-noise standard deviation
$\sigma_{\Omega}$. 
The evaluation is restricted to $\sigma_\Omega\geq900$
a.u., corresponding to a conservative
receiver-noise-limited operating regime, as
established by Eq.~\eqref{eq:noise_threshold}.
As $\sigma_{\Omega}$ increases, the vessel-identification accuracy
of both estimators decreases, while the ML estimator
consistently outperforms the NMF baseline across the entire plotted range.
At the reference operating point $\mathrm{SNR}_0=10$~dB,
corresponding to $\sigma_{\Omega}=1150$~a.u.,
the ML estimator attains a vessel-identification accuracy of about $0.98$,
whereas the NMF baseline achieves about $0.87$.
This performance gap is consistent with the fact that the ML estimator
exploits both the temporal shape and the absolute fluorescence amplitude
of the received signal, whereas NMF primarily measures
similarity in temporal shape.
\section{Conclusion and Outlook}
\label{sect:conclusion}

Conventional MC-based source localization approaches are not directly applicable to tumor localization, as they typically assume impulsive molecular release, whereas tumors release biomarkers continuously at unknown rates, with detectable concentrations often reached only at later stages. In this paper, we proposed CTs for active tumor localization using pH-responsive polymersomes containing SNARF dye. We developed an end-to-end model that combines chemical activation and recovery, vascular transport, and fluorescence readout to enable downstream distance estimation in single-path networks and joint vessel–position localization in multi-path networks.

Numerical results demonstrate that CTs provide temporal information absent from BA sensing, which enables intra-vessel localization and distinguishing vessels that produce identical BA signatures. The proposed ML estimator also outperforms NMF by exploiting fluorescence amplitude information. However, localization accuracy is limited by chemical-memory decay, overlapping path signatures, and receiver noise, with precise intra-vessel localization remaining challenging even when vessel identification is reliable.

Future work will address uncertainties in vascular topology, transport parameters, and post-tumor pH exposure, including spatially resolved exposure modeling and parameter calibration. Further extensions will explore multiple transmitters and receivers, CTs with different recovery timescales, and multi-wavelength or ratiometric readout. Experimental validation using microfluidic vascular networks will assess the feasibility of the proposed approach under realistic conditions.

\bibliographystyle{IEEEtran}
\bibliography{references}

\end{document}